\documentclass[journal]{IEEEtran}
\ifdefined\pdfminorversion\pdfminorversion=7\relax\fi
\usepackage[T1]{fontenc}
\usepackage{amsmath,amssymb,bm}
\usepackage{graphicx}
\usepackage{booktabs,tabularx,array,multirow}
\usepackage{cite}
\usepackage[caption=false,font=footnotesize]{subfig}
\usepackage{url}
\usepackage[hidelinks]{hyperref}
\newcolumntype{Y}{>{\raggedright\arraybackslash}X}
\begin{document}
\title{A Review of Interpretable AI for Anti-Jamming and Clutter Suppression in Digital Array Radar}
\author{Yizhen~Jia, Rong~Fan, Wenqin~Wang, Shunsheng~Zhang, Limin~Gui, and~Wenkai~Jia%
\thanks{This work was supported under Grant XX. \textit{(Corresponding author: Yizhen Jia.)}}%
\thanks{Yizhen Jia and Rong Fan are with the Civil Aviation Flight University of China, 611731, China (e-mail: jiayizhen@cafuc.edu.cn,  fanrong@cafuc.edu.cn).}%
\thanks{Wenqin Wang, Shunsheng Zhang, and Limin Gui are with the University of Electronic Science and Technology of China, Chengdu 611731, China.(e-mail: wqwang@uestc.edu.cn, zhangss@uestc.edu.cn)}%
\thanks{Wenkai Jia is with Southwest Jiaotong University, Chengdu 611731, China. (e-mail: mrwenkaij@126.com)}}
\markboth{IEEE Transactions on Antennas and Propagation}{Jia \MakeLowercase{\textit{et al.}}: Interpretable AI for Anti-Jamming and Clutter Suppression in Digital Array Radar}
\maketitle
\begin{abstract}
Anti-jamming and clutter suppression in digital array radar are increasingly challenged by complex electromagnetic environments and cognitive electronic warfare. The performance of conventional analytical methods is limited by model mismatch, whereas purely data-driven deep learning methods often suffer from limited interpretability, poor generalization, and substantial training data requirements. These limitations can be mitigated by incorporating prior knowledge of radar physics into explainable artificial intelligence (AI) models. This article presents a comprehensive review of interpretable methods for anti-jamming and clutter suppression in digital array radar. The echo separation mechanisms of waveform-diverse radar, frequency diverse array radar, and multiple-input multiple-output radar are systematically compared. The statistical characteristics of ground, weather, and sea clutter are examined, together with the waveform correlation and spatial coherence of various types of interference. According to how physical knowledge is incorporated into neural networks, existing methods are classified into three categories, namely, physics-guided representation and constraint networks, model-driven learning and algorithm unrolling networks, and domain knowledge-embedded networks. For each category, the mechanisms through which physical knowledge enhances interpretability are analyzed, and representative methods are compared across different radar applications. Finally, key technical challenges and promising research directions are identified for the development of next-generation intelligent radar systems.
\end{abstract}

\section{Introduction}
\IEEEPARstart{D}{igital} array radar development has been driven in part by the need to detect small targets in severe clutter and in the presence of multiple interferers~\cite{cantrellDevelopmentDigitalArray2002}. Digitizing the array channels gives the processor access to their relative amplitudes and phases. Digital beamforming uses these degrees of freedom to form several beams in parallel and share the aperture among radar functions~\cite{WuManQing2008}. Designers can also trade processing bandwidth and channel count against dynamic range, manufacturing cost, and reliability~\cite{cantrellDevelopmentDigitalArray2002,WuManQing2008}.

A digital array retains the complex echoes from individual receive channels. Consider two spectral peaks in the same range cell. A waveform-diverse radar can compare their matched-filter responses to different transmit codes~\cite{r4Zhu2021WaveformDiversity}. A frequency diverse array (FDA) radar can examine how the phase varies with the carrier frequency of each element~\cite{enarSammartino2013FrequencyDiverse}. A multiple-input multiple-output (MIMO) radar can exploit the spatial phase relationships among transmit--receive channel pairs~\cite{bechterAnalytical2017}. These observations help distinguish targets from strong range-ambiguous clutter and other emitters. The information recorded at the receiver determines which inputs a network can use, which operations it can retain, and which parameters it can estimate.

High multichannel data rates and increasingly complex electromagnetic environments place heavy demands on fully digital signal processors. Airborne and maritime radars encounter heterogeneous ground and sea clutter~\cite{ZhangLiang2016,wangNonhomogeneous2022}. Range ambiguity can superimpose returns from several illuminated regions in one range cell~\cite{WangWenQin2022}. Digital radio frequency memory (DRFM) enables a jammer to store and retransmit replicas of the probing signal~\cite{jiaDRFMJammingSignal2025,ZhaoZhongChen2024}. Their correlation with the transmitted waveform produces peaks after matched filtering. For example, interrupted-sampling repeater jamming (ISRJ) can generate a train of false targets that complicates detection and tracking~\cite{ZhouHongPing2022}. Dense false-target jamming (DFTJ) can both create spurious detections and mask the true return~\cite{ZhouHongPing2022,banerjeeHybridFalse2025}. Spectrum sharing raises a related problem of coexistence between radar and communication systems~\cite{zhangOverviewSignalProcessing2021}. In dense radar deployments, overlapping frequency sweeps can cause mutual interference~\cite{zhangFUASnet2024,r4Goppelt2010MutualInterference}.

The choice of a signal model determines which environmental changes the processor can accommodate~\cite{CuiGuoLong2022}. For example, adaptive beamforming can explicitly model array deformation~\cite{jiaRobust2024}, and sparse recovery for space--time adaptive processing (STAP) can account for intersubarray gain, phase, and displacement errors~\cite{cuiRobustSRSTAPAlgorithms2024}. Conventional covariance-based STAP relies on representative training snapshots. Heterogeneous clutter reduces the number of independent, identically distributed snapshots available for estimating the interference covariance matrix~\cite{huClutter2026}.

Five limitations are particularly relevant.
\begin{itemize}
\item \textit{Statistical model mismatch.} Clutter statistics can vary between the training cells and the cell under test~\cite{huClutter2026}. A jammer can also change its strategy in response to radar actions~\cite{zhangRadarJammingDecisionMaking2023,pengEnhancedRadar2024}, making past observations less representative of subsequent interference.
\item \textit{Computational complexity.} Iterative methods include the alternating direction method of multipliers (ADMM) for joint waveform and receive filter design~\cite{Raei2020admm}, orthogonal matching pursuit (OMP) for sparse clutter recovery~\cite{slesickaOMP2020}, and the iterative shrinkage-thresholding algorithm (ISTA) and its accelerated variants~\cite{kimAnother2018,overdevestNeurallyAugmentedDeep2024}. At high multichannel data rates, the cost per iteration and the number of iterations both affect real-time operation~\cite{zouDUCGSTAPMethod2022}.
\item \textit{Signal integrity.} If the target and interference occupy overlapping subspaces, suppressing the interference can attenuate the target. A polarization notch can distort the amplitude and phase of the target return~\cite{xiangPolarization2017}. Bandstop filtering of radar amplitude images can also remove target energy and image detail~\cite{shenLightweightNetworkRadio2025}.
\item \textit{Parameter sensitivity.} Sparse recovery requires regularization parameters that balance data fidelity and sparsity. Selecting these parameters becomes difficult when the available training cells or array errors change~\cite{zouDUCGSTAPMethod2022}.
\item \textit{Hardware nonidealities.} Mutual coupling and channel gain and phase errors alter the array response used by STAP~\cite{biSTAP2025}. In FDA--MIMO radar, mismatch in the transmit--receive or Doppler steering vector also affects moving-target detection~\cite{huangRobust2024}.
\end{itemize}

These limitations have motivated research on cognitive processing and adaptive countermeasures~\cite{CuiGuoLong2022,FangYuYuan2024}. Deep neural networks (DNNs) learn nonlinear representations from data~\cite{lecunDeep2015}. Radar applications include clutter spectrum estimation~\cite{huClutter2026}, jamming recognition~\cite{wangRadar2025}, small-target detection~\cite{wagnerSmall2024}, and joint waveform and receive filter optimization in non-Gaussian clutter~\cite{jiaRiemannian2025}. In a purely data-driven network, the physical meaning of intermediate features can be difficult to establish~\cite{mongaUnrolling2021}. Specific challenges include generalization across sea states~\cite{zhaoMeta2025}, recovery of echoes mixed with jamming~\cite{chenActive2023}, limited access to labeled interference measurements~\cite{zhangFUASnet2024}, and the computational cost of processing large radar images~\cite{shenLightweightNetworkRadio2025}. For sea clutter, complex-valued networks use wavelet convolution and attention~\cite{xuEndtoendSeaClutter2025} or a power spectral density constraint~\cite{zhuSea2022} to exploit signal structure.

\begin{figure*}[!t]
\centering
\includegraphics[width=.78\textwidth]{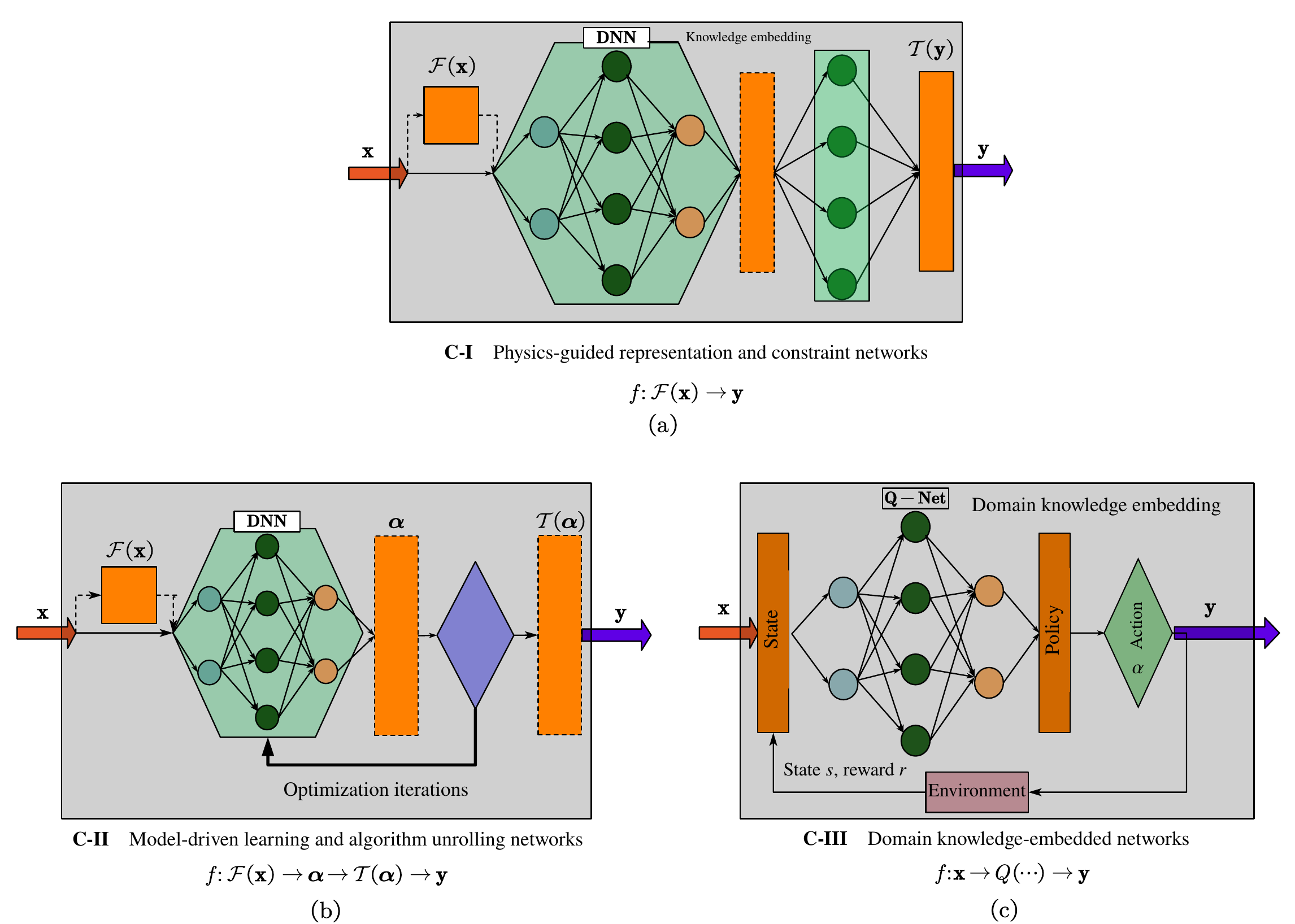}
\caption{Three categories of explainable AI in radar signal processing.}
\label{FiveNet}
\end{figure*}

Researchers have therefore combined radar domain knowledge with deep learning in approaches known as explainable AI or physics-driven AI. This article reviews recent advances in interpretable methods for anti-jamming and clutter suppression in digital array radar. Fig.~\ref{FiveNet} distinguishes three categories according to the source of interpretability.
\begin{enumerate}
\item \textit{C-I. Physics-Guided Representation and Constraint Networks (PGRC-Net).} Interpretability derives from the physical meaning of the input features and the physical constraints on learning. Time--frequency transforms, space--time spectral analysis, and related operations produce physically meaningful input representations. Loss functions or constraint operators incorporate prior knowledge such as sparsity, low rank, or constant modulus to guide the network toward mappings consistent with the underlying physics.
\item \textit{C-II. Model-Driven Learning and Algorithm Unrolling Networks (MDAU-Net).} A mathematical correspondence between inference and classical signal processing algorithms makes the inference process interpretable. Unrolling iterative optimization algorithms such as ADMM and ISTA yields a cascade of layers with learnable step sizes, regularization coefficients, and thresholds. Each layer implements a specific mathematical operation and a corresponding physical processing step.
\item \textit{C-III. Domain Knowledge-Embedded Networks (DKE-Net).} Interpretability follows from the physical meaning of the network outputs and their effect on radar behavior. A deep network acts as a module in a conventional processing chain to estimate quantities such as the clutter covariance matrix, interference parameters, or adaptive filter weights. In cognitive radar, environmental observations and radar operating parameters jointly define the decision state. The signal-to-interference-plus-noise ratio (SINR), probability of detection, and resource consumption determine the utility of a decision. Environmental sensing, policy selection, and performance feedback form a closed optimization loop.
\end{enumerate}

The three categories explain the basis for learning, the inference process, and system behavior, respectively. A method can exhibit interpretability at several levels. We assign it to a category according to the primary mechanism by which it incorporates physical knowledge. Research groups worldwide have investigated all three categories extensively. We use this taxonomy to synthesize their findings and identify challenges and research directions for next-generation intelligent radar.

We first examine how the three radar architectures acquire observations and how clutter and interference differ across observation dimensions, then examine each network category. Clutter covariance estimation illustrates the distinction. The input space--time spectrum reflects the relationship between the array and platform motion. The unrolled iterations describe the spectral estimation process. The output covariance determines how the adaptive detector weights components from different directions and at different velocities. These are the three objects of interpretation in Fig.~\ref{FiveNet}.

\section{Principles of Explainable AI and Signal Processing Models}
A common mathematical description provides a basis for comparing interpretable methods. We use a general signal processing model for digital array radar in complex electromagnetic environments to define physical interpretability and describe how existing approaches integrate physical knowledge into deep learning at different levels.

\subsection{Intelligent Radar Signal Processing Model}
\label{C21}
Consider a digital array radar with $N$ elements that transmits $Q$ pulses per coherent processing interval (CPI) and collects $L$ samples per pulse. The three-dimensional echo data $\mathbf{X}\in\mathbb{C}^{N\times L\times Q}$, indexed by space, fast time, and slow time, can be modeled as a linear superposition of target echoes, ground and sea clutter, active jamming, and thermal noise. The tensor $\mathbf{X}$ contains all receiver observations and provides a common input to analytical and AI-based processing.

Radar signal processing seeks a mapping $f:\mathcal{X}\rightarrow\mathcal{S}$ from the observation space $\mathcal{X}$, with $\mathbf X\in\mathcal X$, to the space $\mathcal{S}$ of physical target features. These include range, velocity, angle, and multidimensional micro-Doppler or imaging features. Conventional analytical solutions assume specific statistical priors for interference and clutter and extract target information in the time, frequency, and spatial domains. Examples include matched filtering~\cite{liaquatEndtoend2024}, constant false alarm rate (CFAR) detection~\cite{HeYouLeiDa2025}, STAP~\cite{cuiRobustSRSTAPAlgorithms2024}, and adaptive beamforming~\cite{bechterAnalytical2017,jiaRobust2024}. The mapping can also be learned at a specific stage of the processing chain. For example, a STAP-informed network estimates clutter removal weights from local complex samples~\cite{vegaSTAPinformed2024}. The resulting filter retains a defined role in the receiver.

Two physical properties of unwanted signal components can invalidate conventional model-based approaches in complex electromagnetic environments.

\textit{a) Nonstationarity of heterogeneous clutter.} At low grazing angles, sea clutter can exhibit large amplitude fluctuations. The K and Weibull distributions are two candidate models for the envelope~\cite{r4Ward1981CompoundSeaClutter,addLi2026WaveInversion}. Invariance theory provides a basis for CFAR detection under specified non-Gaussian clutter models~\cite{tangInvarianceTheoryAdaptive2020}. A separate issue is spatial heterogeneity~\cite{wangNonhomogeneous2022}. The covariance matrix $\mathbf{R}_c=E[\mathbf{c}\mathbf{c}^{H}]$ can vary with range, and a shortage of representative training snapshots degrades sample matrix inversion STAP~\cite{huClutter2026,enenLin1999RobustSTAP}.

\textit{b) Coherence and agility of sophisticated jamming signals.} DRFM-based slice repeater and interrupted-sampling repeater signals retain portions of the probing waveform~\cite{jiaDRFMJammingSignal2025,ZhaoZhongChen2024,ZhouHongPing2022}. Their matched-filter responses can resemble those of genuine targets. A jammer that changes its retransmission pattern also changes the structure of the false returns~\cite{WangHaiBin2025}. These effects complicate discrimination with an energy threshold or a fixed filter.

Heavy tails in the amplitude distribution, statistical differences between range cells, and changes over time within a scattering region describe distinct properties of the probability distribution, spatial heterogeneity, and temporal nonstationarity, respectively. Even when amplitudes within a given cell follow a consistent heavy-tailed distribution, neighboring cells can differ in mean power and spectral shape. Section~\ref{sec:added-env} examines how these three properties affect sample selection and detection.

Data-driven methods typically use a DNN to learn the nonlinear mapping $f:\mathcal X\rightarrow\mathcal S$. A common model facilitates the analysis of physically motivated modifications, including feature preprocessing, loss constraints, and algorithm unrolling. An $L$-layer DNN $\mathcal{N}_{\Theta}$ is a composition of parameterized functions. For input $\mathbf{u}_0$ and output $\mathbf{u}_L$, forward propagation consists of nested nonlinear transformations
\begin{equation}\label{eq2}
\begin{aligned}
\mathbf{u}_L &= \mathcal{N}_{\Theta}(\mathbf{u}_0)\\
 &= f_L(\dots f_k(\dots f_1(\mathbf{u}_0;\rho_1);\rho_k)\dots;\rho_L).
\end{aligned}
\end{equation}
Here, $\mathbf{u}_0\in\mathcal X$ denotes the radar observation tensor or features derived from it, $\rho_k$ contains the parameters of layer $k$, and $f_k(\cdot;\rho_k)$ typically combines a linear transformation, such as a convolution or a fully connected operation, with a nonlinear activation. The feature output of layer $k$ is
\begin{equation}
\mathbf{u}_k=f_k(\mathbf{u}_{k-1};\rho_k)
=\sigma_k(\mathbf W_k\mathbf u_{k-1}+\mathbf b_k),
\end{equation}
where $\Theta=\{\mathbf W_k,\mathbf b_k\}_{k=1}^L$ comprises the weight matrices and bias vectors to be optimized. The activation $\sigma_k(\cdot)$ can be a rectified linear unit (ReLU), a sigmoid, or a complex-valued function designed for coherent radar signals.

Given a training set $\mathcal{D}=\{(\mathbf x^{(i)},\mathbf s^{(i)})\}_{i=1}^{N_t}$ of $N_t$ radar inputs paired with their target feature labels, training seeks the parameters $\Theta^*$ that minimize the empirical risk associated with loss $\mathcal L$,
\begin{equation}
\Theta^*=\arg\min_{\Theta}\frac{1}{N_t}\sum_{i=1}^{N_t}
\mathcal L\bigl(\mathbf s^{(i)},\mathcal N_{\Theta}(\mathbf x^{(i)})\bigr).
\end{equation}

Combining the radar signal model with this network architecture yields a parameterized mapping from multidimensional observations to physical target features or clean signals. The input $\mathbf u_0$ represents the channel snapshots $\mathbf X$ or transform-domain features such as the range--Doppler (RD) spectrum or the two-dimensional space--time spectrum. The output $\mathbf u_L$ represents the physical quantities $\mathbf s^*$ to be estimated. At inference time, the network maps the input $\mathbf u^*$ to the estimated target features $\mathbf s^*=\mathcal N_{\Theta^*}(\mathbf u^*)\in\mathcal S$.

This model underlies conventional black-box training and identifies where physical knowledge can enter an interpretable model. Physical features can enter through $\mathbf u_0$, a physical regularizer through $\mathcal L$, and an iterative physics-based algorithm through the layer mappings $f_k$.

\subsection{Digital Array Radar Architectures and Interference Suppression}
\label{sec:added-config}
\begin{figure*}[!t]
\centering
\includegraphics[trim=2pt 2pt 2pt 2pt,width=0.96\textwidth]{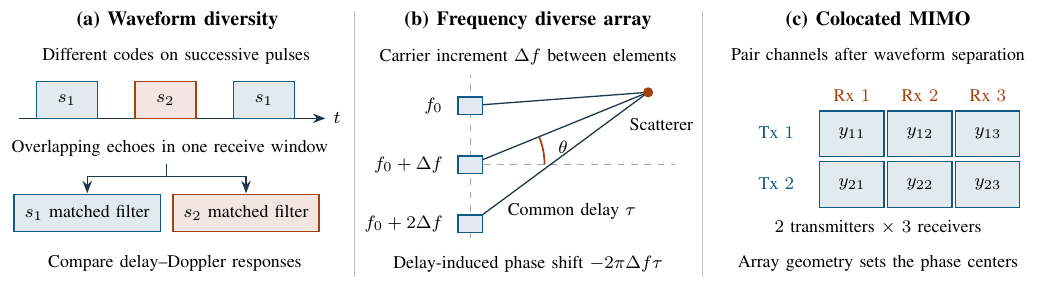}
\caption{Observation dimensions defined by the transmitted waveforms, element carrier frequencies, and transmit--receive channel pairs.}\label{fig:pilot-axes}
\end{figure*}

The spatial dimension of $\mathbf X$ in Section~\ref{C21} comprises $N$ receive elements. Element-level digitization retains the individual channel signals for digital beamforming~\cite{enarSchvartzman2026Horus}. Combining channels before network processing determines which spatial combinations remain available. In phased array weather radar, for example, precomputed beamforming weights have been used to suppress ground clutter in precipitation observations~\cite{enarWada2024DBF}. Fig.~\ref{fig:pilot-axes} relates the transmission scheme to the observations available at the receiver. Waveform diversity exploits differences between pulses or elements. An FDA exploits carrier frequency offsets between elements. MIMO radar uses observations from multiple transmit--receive paths. These mechanisms can coexist. For example, FDA--MIMO radar separates waveforms to retain the echo from each transmit channel, while carrier offsets make the interchannel phase depend on propagation delay~\cite{r4Zhu2021WaveformDiversity,WangWenQin2022,enarSammartino2013FrequencyDiverse}.

\subsubsection{Waveform-Diverse Radar}
Pulse repetition can cause echoes from different ranges to arrive in the same receive window. If adjacent pulses use different phase codes or carrier frequencies, the receiver can use these differences to associate overlapping echoes with their transmitted pulses. For transmitted waveforms $s_p(t)$ and $s_q(t)$, the cross-ambiguity function at relative delay $\tau$ and Doppler shift $\nu$ is
\begin{equation}
\label{eq:added-ambiguity}
\chi_{pq}(\tau,\nu)=\int s_p(t)s_q^*(t-\tau)
\mathrm{e}^{-\mathrm{j}2\pi\nu t}\mathrm{d}t .
\end{equation}
For $p=q$, \eqref{eq:added-ambiguity} describes the delay--Doppler response of a single waveform. For $p\ne q$, its magnitude measures leakage from one waveform into the matched-filter channel of the other. Waveform diversity and the number of transmit elements make distinct contributions to MIMO radar performance~\cite{r4Friedlander2013Waveform}. Even when the waveforms are orthogonal at zero delay and zero Doppler, uncompensated Doppler shifts can leave residual energy in other channels after waveform separation~\cite{enarWang2020WaveformSeparation}.

Experiments on ambiguous returns in Doppler weather radar reveal the connection between waveform diversity and the clutter spectrum. Frush \emph{et al.}~ used phase coding to separate overlapping weather echoes and examined how transmit phase noise affected recovery of the weaker echo spectrum\cite{r5aFrush2002SZField}. Chandrasekar and Kumar combined simulations and field data from the dual-frequency, dual-polarization Doppler radar (D3R) to evaluate interpulse frequency diversity for suppressing and recovering second-trip echoes~\cite{r4Chandrasekar2020Interpulse}. Frequency switching changes interpulse correlation, so the recovered radial velocity and spectral width also reflect the effects of waveform processing on weather echoes.

Joint element--pulse coding changes the correlation of clutter from different range ambiguity intervals across transmit--receive channels. Field trials of a waveform-diverse array prototype in phased-array, MIMO, and element--pulse coding modes showed that all three modes suppressed strong clutter but retained different amounts of target power~\cite{r4Zhu2021WaveformDiversity}. Song \emph{et al.} derived the rank of range-ambiguous clutter for airborne element--pulse coded MIMO radar~\cite{r4Song2026EPCClutter}. Their numerical results showed that the ratio of transmit to receive element spacing, Doppler ambiguity, and range ambiguity jointly determine the dimension of the clutter subspace. The measured target power and the modeled clutter subspace both indicate that evaluations of waveform diversity should account for residual clutter and retained target energy.

The effectiveness of waveform diversity against mutual interference depends on the receiver's ability to distinguish leakage between its own channels from external signals. Kumbul \emph{et al.} demonstrated coherent multichannel processing of phase-coded frequency-modulated continuous-wave (FMCW) signals in hardware and compared sidelobe levels for different codes~\cite{enarKumbul2023CoherentFMCW}. Their subsequent simulations~\cite{r5aKumbul2024PCFMCW} examined interference from other radars and self-interference among transmit channels separately.

\subsubsection{Frequency Diverse Array Radar}
Carrier offsets between FDA elements make the instantaneous transmit beampattern a function of range, angle, and time~\cite{r4Secmen2007FDA,WangWenQin2022}. Once the receiver aligns the frequency channels to a common time reference and corrects their initial phases, a common propagation delay $\tau$ introduces a phase difference of $-2\pi(f_m-f_0)\tau$ between carrier $f_m$ and reference carrier $f_0$. This term and the spatial phase due to element position jointly determine the range--angle response. Bilal \emph{et al.} conducted wired and free-space measurements using software-defined radios~\cite{r5aBilal2026FDAMeasurement}. They performed offline calibration and combination of complex signals collected independently at different frequency offsets. The resulting receive range--angle maps were stable in short-range static scenes. Peak position and peak sidelobe level characterized the response after phase alignment.

Range ambiguity can place ground scatterers at different slant ranges in the same apparent range cell. For a forward-looking array, Hu \emph{et al.} showed that frequency stepping broadens the space--time clutter spectrum and causes phase migration with range~\cite{r4Hu2013FDAClutter}. The latter shifts the spatial frequencies of clutter in different ambiguity intervals relative to one another. Cai \emph{et al.} exploited this range dependence in non-sidelooking airborne FDA--MIMO radar~\cite{enarCai2019FDAClutter}. They separated clutter from different ambiguity intervals in the joint transmit--receive domain and processed residual clutter from the current interval in the angle--Doppler domain. For sea clutter with limited training samples, Wang \emph{et al.} numerically studied atomic norm spectral estimation for suppressing range-ambiguous clutter~\cite{r4Wang2025FDASTAP}. The first two studies explain why clutter from different ambiguity intervals can be separated. The third examines how accurately the associated spectral structure can be estimated with few samples.

When external emissions coexist with clutter, transmit channels also provide information about the origin of each component. A model of radar and communications spectrum sharing was used to study how communication signals and mainlobe deception jamming jointly affect FDA--MIMO radar detection. Simulations compared output SINR under a communication rate constraint~\cite{r4Xu2025FDACoexistence}. Jia \emph{et al.} studied transmit--receive space--time responses in the presence of both range-ambiguous clutter and scatter-wave jamming~\cite{ad26JiaRangeClutter}. They numerically compared moving-target detection in clutter alone, in clutter with scatter-wave jamming, and in clutter with Doppler-modulated scatter-wave jamming. These results relate phase differences at the receiver to detection performance and provide a reference for identifying the physical origin of residual peaks in network outputs.

\subsubsection{Colocated and Distributed MIMO Radar}
Colocated MIMO radar uses separable transmit waveforms to arrange the echoes at each receive element by transmit channel, forming a virtual array. With $M$ separable transmit channels and $N$ receive channels, the system produces $MN$ transmit--receive pairs. The array geometry determines the number of distinct phase centers~\cite{r4LiStoica2007Colocated}. Target echoes and ground clutter follow a transmit--scatter--receive path. Signals coupled directly from a neighboring radar can reach the receive array without scattering from the target. Using a 76-GHz automotive radar prototype, Bechter \emph{et al.} found that the physical receive aperture limited direction-of-arrival estimation for direct interference, whereas target angle estimation could still exploit the virtual aperture~\cite{bechterAnalytical2017}. Beamforming provided an SINR gain of up to 12.5~dB for the reported interferer and target geometry. Jin \emph{et al.} further analyzed how timing, carrier frequency, and slow-time code differences between radars affect the spatial response of mutual interference~\cite{r5aJin2025SpatialMutual}. They validated the model in signal- and system-level simulations. For multichannel separation networks, target peak amplitude measures energy recovery, while interchannel phase differences and angular bias indicate how well spatial information is preserved.

Distributed MIMO radar observes a scattering region from multiple aspects. The sum of the two propagation distances determines the delay for each transmit--receive path, and its rate of change determines the Doppler shift. The correlation of scattering fluctuations across aspects affects the statistical diversity gain~\cite{r4Fishler2006SpatialDiversity}. Fioranelli \emph{et al.} collected simultaneous monostatic and bistatic sea clutter data using NetRAD~\cite{r5aFioranelli2016NetRAD}. In the measured geometry, cross-polarized bistatic sea clutter generally exhibited less pronounced amplitude spikes than simultaneously recorded copolarized bistatic and monostatic returns. D{\"u}rr \emph{et al.} used measurements from a 150-GHz multistatic MIMO network to examine how signal combination and phase noise affect coherent imaging~\cite{enarDuerr2022CoherentNetwork}.

\subsection{Physical Characteristics and Separability of Clutter and Interference}
\label{sec:added-env}
In the multichannel observation tensor $\mathbf X$ of Section~\ref{C21}, clutter and interference can both raise the local background level or produce peaks close to a target peak. Clutter arises when the environment scatters the radar's own transmitted signal back to the receive array. Transmit illumination, scatterer motion, and receive geometry jointly determine its amplitude and phase. Interference includes signals from other emitters as well as leakage and coupling between channels within the radar. The correlation between an interfering waveform and the radar waveform determines its matched-filter response. When clutter and interference overlap in range, Doppler, or angle, the channel phases, waveform indices, and pulse-to-pulse evolution preserved by a digital array provide additional information for distinguishing their origins~\cite{bechterAnalytical2017,r5aKumbul2022InterferenceStudy}.

\subsubsection{Scattering From Weather, Land, and the Sea Surface}
The spectral shape of ground clutter depends on platform motion and the spatial distribution of ground scatterers. For a stationary platform viewing fixed objects, most echo energy lies near zero Doppler. In airborne radar, the projection of platform velocity varies with the line of sight. Stationary scatterers at different azimuths on the same range ring therefore have different radial velocities and form a clutter ridge in the angle--Doppler plane. Terrain relief, changes in land cover, and strong local scatterers alter the power distribution along the ridge. Lin and Blum~\cite{enenLin1999RobustSTAP} used measured multichannel airborne radar data to evaluate covariance estimation aided by prior knowledge of clutter structure when strong scatterers occupied some training cells. Planar-array simulations jointly estimated clutter representation coefficients and element errors~\cite{r5aXiao2021Heterogeneous}. The former study examined background differences between reference cells and the cell under test. The latter further distinguished changes in the scattering distribution from array response mismatch in space--time processing.

Weather echoes arise from hydrometeors within the resolution volume. Their Doppler spectrum reflects the radial velocity distribution of the scattering particles. When the mean radial wind speed is near zero and wind shear is weak, precipitation and stationary ground returns can both concentrate near zero Doppler. A fuzzy classifier identified anomalous propagation ground echoes in volume scans using their limited vertical extent, spatial variability, and low radial velocities~\cite{r4Jiang2009GroundClutter}. Hubbert \emph{et al.}~\cite{r4Hubbert2009GroundClutter} analyzed the phase consistency of ground returns. Golbon-Haghighi and Zhang~\cite{enenGolbon2019GroundClutter} combined phase fluctuations in horizontal and vertical polarization channels with the cross-correlation coefficient between two scans. They tested the ability of dual-polarization weather radar to distinguish low-velocity weather returns from ground clutter. In a case of stratiform precipitation over a wind farm observed by German weather radar, Frech \emph{et al.}~\cite{addFrech2026Turbine} found that turbine clutter affected the depolarization ratio over a larger area than it affected reflectivity.

Amplitude fluctuations and spectral variations in sea clutter reflect local scattering intensity and scatterer motion, respectively. Ward~\cite{r4Ward1981CompoundSeaClutter} modeled high-resolution sea clutter as a compound process consisting of texture and speckle. Over a window in which the local texture is approximately constant, a clutter snapshot can be written as $\mathbf c=\sqrt{\xi}\,\mathbf g$, where the positive random variable $\xi$ represents local mean power and $\mathbf g$ is zero-mean, circularly symmetric complex Gaussian speckle with unit variance in each component. Independent gamma-distributed texture and Gaussian speckle yield a K-distributed single-channel envelope. Measurements of sea spikes have been used to characterize their amplitude, temporal correlation, and Doppler spectra~\cite{r5aHuang2015SeaSpikes}. Zhang \emph{et al.} compared mean and short-time spectral models using shore-based P- and S-band measurements from the Yellow Sea. Their analysis accounted for frequency shifts and spectral broadening due to Bragg scattering, whitecaps, and breaking waves~\cite{r5aZhang2018Doppler}.

Geometry and polarization also affect the choice of a statistical model for sea clutter. Fioranelli \emph{et al.}~\cite{r5aFioranelli2016NetRAD} compared amplitude distributions and Doppler spectra for copolarized and cross-polarized channels using simultaneous monostatic and bistatic NetRAD data. An X-band maritime radar experiment recorded meteorological and hydrological conditions together with target tracks, providing an independent reference for identifying the sources of strong scattering points~\cite{r4Liu2019SeaRadarData}. Li \emph{et al.}~\cite{addLi2026WaveInversion} compared five amplitude distributions using 3673 sea clutter samples from a tower-mounted nonscanning pulsed radar. The measurements provide an empirical basis for selecting an amplitude model for a given set of observation conditions.

\subsubsection{Clutter Nonstationarity}
\begin{figure*}[!t]
\centering
\includegraphics[trim=2pt 2pt 2pt 2pt,width=0.94\textwidth]{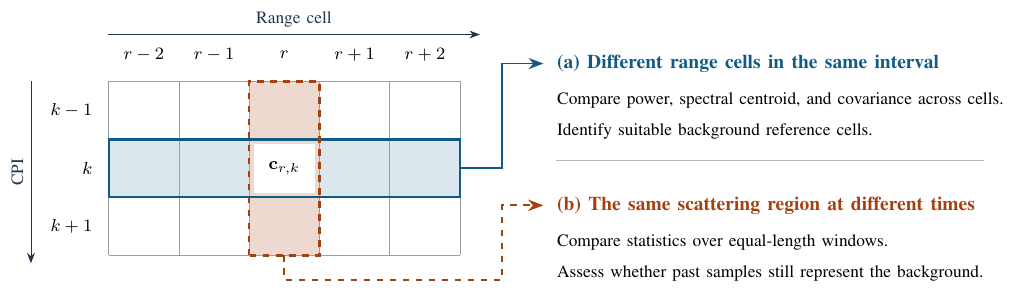}
\caption{Range and temporal nonstationarity. The solid and dashed outlines identify the two sets of cells used for comparison.}\label{fig:env-axes}
\end{figure*}

Let $\mathbf c_{r,k}$ denote a space--time clutter snapshot in range cell $r$ during CPI $k$. Let $\boldsymbol{\eta}$ specify the observation conditions, including beam pointing, platform motion, polarization, and transmit and receive channel configurations. The local clutter covariance is
\begin{equation}
\label{eq:env-local-cov}
\mathbf R_{\rm c}(r,k\mid\boldsymbol{\eta})
=\operatorname{Cov}(\mathbf c_{r,k}\mid\boldsymbol{\eta}).
\end{equation}
For fixed observation conditions and zero-mean clutter, \eqref{eq:env-local-cov} reduces to the second moment of the clutter snapshot in Section~\ref{C21}. As shown in Fig.~\ref{fig:env-axes}, comparing power, spectral centroid, and covariance across range cells in a fixed observation interval characterizes range nonstationarity. Comparing the statistics of the same scattering region over successive intervals characterizes temporal nonstationarity. For example, range cells on opposite sides of a coastline sample land and sea during the same observation. The power difference between the two groups reflects the change in surface cover. When short-time spectral peaks over the same patch of sea drift as waves evolve, successive spectral estimates indicate whether the background model remains applicable. Zhang \emph{et al.}~\cite{r5aZhang2026LongtimeSea} studied coherent detection when nearshore sea clutter spectra vary rapidly with range and fewer reference cells than integrated pulses are available. They evaluated long-time adaptive detection using measured P- and X-band data.

\subsubsection{Characteristics of Interference Sources}
Interference at the receiver can originate from leakage and channel coupling within the radar, mutual interference from other radars, or intentional external jamming. By effect, active jamming can be classified as noise jamming, deception jamming, or composite jamming that combines multiple effects~\cite{ZhouHongPing2022,ZhaoZhongChen2024}.

Noise jamming introduces additional energy into the receiver bandwidth and reduces the received SINR. Occupied bandwidth, duration, and interchannel correlation characterize its frequency, time, and spatial properties, respectively. Deception jamming can produce target-like peaks after matched filtering. Their positions correspond to apparent ranges or velocities. Analysis and simulation of DRFM retransmissions received by a MIMO radar showed that phase quantization and the retransmission scheme affect both dominant and spurious spectral components~\cite{jiaDRFMJammingSignal2025}. Interference recognition can thus exploit matched-filter responses to the transmitted waveforms, spatial phase relationships among transmit and receive channels, and consistency of motion across successive observations. Composite jamming can raise the background and generate multiple target-like peaks within a single observation window. One study examined correlations among features from multiple domains~\cite{r5aZhang2024Recognition}. Lv \emph{et al.}~\cite{lvMultilabel2024} formed 63 combinations from six types of individually measured jamming signals to test multilabel recognition. In such tests, per-component miss and false alarm rates can reveal errors that an overall accuracy measure conceals.

Mutual radar interference can raise the noise floor or produce additional spectral peaks~\cite{r4Goppelt2010MutualInterference}. In FMCW radar, the relationship between the two frequency sweeps and the receive bandwidth jointly determine how long the beat signal remains in the receiver passband. Kumbul \emph{et al.}~\cite{r5aKumbul2022InterferenceStudy} compared mutual interference for different waveform combinations in automotive radar experiments. In controlled tests with commercial radars, Pirkani \emph{et al.}~\cite{enenPirkani2022InterferenceStatistics} found that aperiodic interference had approximately Gaussian noise statistics at the detector input, whereas periodic interference exhibited strong correlation. This explains why mutual interference, noise jamming, and deception jamming can appear similar in a single spectrum.

Emitter activity records, the amplitude and phase of the receive channels, and pulse-to-pulse variations help distinguish otherwise similar observations.

\subsection{Interpretable Methods}
In this review, an interpretable method has a network topology and a forward inference process that can be explained. Its decisions and performance limits can be adjusted and controlled consistently with electromagnetic principles and prior understanding of the underlying phenomena. We distinguish three aspects of physical interpretability in digital array radar.

\textit{a) Architectural interpretability.} Physical priors constrain the network architecture with the aim of keeping its outputs within the physically admissible set, even for out-of-distribution inputs. Radar detection often offers too few labeled examples to learn the full physics of electromagnetic propagation from data alone. With limited measurements, a general-purpose neural network can be adapted through custom layers, complex-valued operations, parameterized activations, or physics-guided losses to approximate the theoretical output of the underlying physical model. A physical regularizer commonly imposes these constraints through the objective
\begin{equation}
\min_{\Theta}\mathcal{L}(\mathbf{s},\mathcal{N}_{\Theta}(\mathbf{x}))
+\lambda\mathcal{R}_{\mathrm{phy}}(\mathcal{N}_{\Theta}(\mathbf{x})),
\end{equation}
where $\mathcal L(\cdot)$ is the empirical loss and $\lambda$ weights the physical penalty $\mathcal R_{\mathrm{phy}}(\cdot)$. For example, a constant-modulus penalty acts on individual samples, whereas an energy penalty such as $\max\{0,\|\hat{\mathbf s}\|_2^2-E_{\max}\}$ acts on the entire predicted waveform $\hat{\mathbf s}$. A spectral penalty instead compares power across frequency bins~\cite{zhuSea2022}. These choices identify which signal properties the network is trained to preserve.

\textit{b) Interpretability of inference.} Classical processing provides a sequence of operations and a physical objective. Examples include accelerated iterative shrinkage for sparse recovery~\cite{kimAnother2018}, linearly constrained minimum variance (LCMV) beamforming~\cite{frostLCMV1972}, and ADMM for joint waveform and filter design~\cite{Raei2020admm}. Algorithm unrolling maps selected iterations into a network of fixed depth~\cite{mongaUnrolling2021}. Radar implementations include unrolled fast ISTA for interference mitigation~\cite{overdevestNeurallyAugmentedDeep2024} and unrolled ADMM for receive beam synthesis~\cite{maFastUnfoldNet2026}.

Each layer $f_k$ corresponds to one iteration, and its parameters $\rho_k$ represent hyperparameters such as the step size and shrinkage threshold. The underlying algorithm makes forward inference interpretable. The layer operations identify which signal constraints are enforced, and the chosen depth fixes the number of updates. If iteration $k$ is $\mathbf{x}^{(k+1)}=\mathcal T(\mathbf x^{(k)};\mathbf H,\mathbf s)$, the corresponding network layer takes the form
\begin{equation}\label{eq7}
\mathbf u_k=f_k(\mathbf u_{k-1};\rho_k)\cong
\mathcal T(\mathbf x^{(k-1)},\mathbf H,\mathbf s).
\end{equation}
For example, consider nonlinear least squares with residual function $\mathbf r:\mathbb C^n\rightarrow\mathbb C^m$, where $m\ge n$. The classical Gauss--Newton update at iteration $k$ is
\begin{equation}\label{9}
\mathbf{x}_{k+1}=\mathbf{x}_k-(\mathbf{J}_k^H\mathbf{J}_k)^{-1}
\mathbf{J}_k^H\mathbf{r}_k.
\end{equation}
A network with the structure of \eqref{9} can use layer $k$ to adaptively approximate the factor that requires matrix inversion,
\begin{equation}\label{eq10}
f_k(\mathbf{x}_k;\rho_k)\cong(\mathbf{J}_k^H\mathbf{J}_k)^{-1}\mathbf{J}_k^H.
\end{equation}
The deterministic iterations then become forward inference steps that can be accelerated,
\begin{equation}\label{11}
\mathbf{u}_{k+1}=\mathbf{u}_k-f_k(\mathbf{u}_k;\rho_k)\mathbf{r}_k.
\end{equation}
This design combines fast computation with a clear physical interpretation of the inference process.

\textit{c) Module interpretability.} Intermediate outputs or decisions must have clear physical meanings in radar. In reinforcement learning, cognitive decision-making, and adaptive parameter design, a DNN often estimates key unknown parameters or generates a policy within a conventional algorithm. Its internal weight updates remain nonlinear. Its outputs, such as adaptive weight vectors, control gains, and action policies, enter a deterministic signal processing chain.

For example, the multimodule STAP network of Liao \emph{et al.}~\cite{liaoSpacetimeAdaptiveProcessing2025} estimates the clutter covariance matrix. Channel attention extracts features, data and prior modules update intermediate estimates, and a hyperparameter module generates elementwise filters $\xi^k$ and $\eta^k$ for these updates. The network uses prior knowledge of the clutter ridge to partition the spatial--Doppler plane. The estimated covariance matrix then enters the conventional adaptive filter, so its effect on clutter suppression can be evaluated separately from the learned updates.

\section{C-I\quad Physics-Guided Representation and Constraint Networks}

PGRC-Net represents a basic form of integration between data and physics in explainable radar signal processing. It emphasizes the \emph{interpretability of the network architecture}.

Raw multichannel space--time snapshots contain considerable redundancy and generally have a lower information density than optical images. Individual signal components also have a low signal-to-noise ratio (SNR) before matched filtering or coherent space--time integration. Feeding these snapshots directly to an end-to-end black-box network often leads to divergence during training or to overfitting. Radar systems routinely operate in noncooperative environments with few available samples. Learning the underlying electromagnetic laws entirely from large labeled datasets is therefore impractical. PGRC-Net incorporates prior knowledge from signal processing by converting raw observations into physically meaningful transform-domain features at the input or by adding regularization penalties to the loss. Small changes to the network topology, activation functions, computational domain, or objective restrict the solution space to physically admissible mappings. Enforcing these restrictions preserves physical consistency even for extreme out-of-distribution inputs and delineates the performance limits and failure conditions of the algorithm.

\subsection{Feature Extraction Networks}
Signal components that overlap in raw radar data are often easier to separate in time, frequency, or space after a suitable transformation. Deterministic operations such as the fast Fourier transform (FFT), short-time Fourier transform (STFT), and singular value decomposition (SVD) yield representations including range--Doppler (RD) spectra, time--frequency maps, wavelet coefficients, and eigenvalue manifolds. These representations give the network an explicit inductive bias by exposing physical differences such as the concentration of energy along the clutter ridge and the texture of smart jamming signals. Table~\ref{TableC1} compares the advantages and limitations of feature embedding methods.

\begin{table*}[!t]
\caption{Feature Extraction Networks for Radar Signal Processing}
\label{TableC1}
\centering
\footnotesize
\setlength{\tabcolsep}{4pt}
\renewcommand{\arraystretch}{1.15}
\begin{tabularx}{\textwidth}{@{}>{\raggedright\arraybackslash}p{.115\textwidth}YYY>{\raggedright\arraybackslash}p{.115\textwidth}@{}}
\toprule
\textbf{Application} & \textbf{Preprocessing and features} & \textbf{Advantages} & \textbf{Limitations} & \textbf{References}\\
\midrule
Clutter suppression and target detection &
RD spectra, SVD, wavelet decomposition, kernel density estimates, graph features, and multistatic micro-Doppler signatures &
Temporal features distinguish target motion from fluctuations in clutter. Spatial and spectral features can improve the visibility of small, slow, low-altitude targets. &
Large matrix factorizations and multidimensional transforms are computationally expensive. Handcrafted features may mismatch complex scenes, making performance highly dependent on preprocessing quality. &
\cite{zhaoMeta2025,xuEndtoendSeaClutter2025,linDeepLearningBased2023,jiaRadarTimingRange2023,zhangFrequencyAdaptiveLearning2023,wuPriori2022,xuAdaptiveSeaClutter2021,ritchieDroneMicroDoppler2017,DengZhenHuaHaiKongBeiJingXiaDiManXiaoMuBiaoFanTanLeiDaDuoYuDuoWeiTeZhengJianMoYuFenXi2024,DuanKeQingLiXiangXingKunWangYongLiangylwangkjld,xingSeaClutterVolterra2018,zhouDualRadarFusion2026,huangMetric2025,MouXiaoGanJiYuINetDeLeiDaTuXiangZaBoYiZhiHeMuBiaoJianCeFangFa2020,suMaritime2022,suRadar2024,chenDigital2026,duanDeep,jingRadar2021,jingRadar2022}\\
\midrule
Jamming and waveform recognition &
RD spectra, cross-ambiguity contours, time--frequency maps, short-time fractional Fourier transforms, bispectra, amplitude and phase, and multidomain fusion &
Time--frequency features separate modulation patterns and support parameter estimation. Multilabel models identify concurrent jammers. Siamese networks can classify signals from few samples. &
Bispectral analysis and searches over transform angles add computation. Window length trades temporal resolution against frequency resolution in the STFT. &
\cite{lvMultilabel2024,zhuRDJCNN2023,shaDiffSwinT2023,mendozaClassificationRadar2017,wuLCOBNN2026,lvRadarDeception2021,YangShaoQiJiYuShiPinTuXiangTeZhengTiQuDeLFMLeiDaYouYuanQiPianGanRaoShiBie2016,zhaoResearchElectronic2019,lanMultiPulseJamming2021,ZhaoRongQiJiYuShiPinYuFenXiDeLeiDaYouYuanGanRaoShiBieFangFaJiShiXian2023,zhuRadarDeception2024,YangXiaoPengJiYuDuanShiFenShuJieFuLiYeBianHuanDeJianXieCaiYangZhuanFaGanRaoBianShiFangFaFuShiPin2019,YangXingYuJiYuShuangPuFenXiDeLeiDaYouYuanQiPianGanRaoShiBie2018,xuDTFTCNetRadarModulation2023,ruihuiIntelligentRecognitionInformation2024,wangApplicationWavelet2024,walenczykowskaRadarSignalRecognition2022,yanRecognitionLPI2025,zhouBayesBispectrum2021,chenRadar2024,DingShaoHuJiYuSSADeDRFMSuDuQiPianGanRaoShiBie20200413,gaoSimulationResearch2019,JiangZhengYunJiYuBingLianShenDuXueXiWangLuoDeLeiDaYouYuanGanRaoZhiNengShiBieFangFaFuShiPin2021,lvAgileFrequency2024,shaoConvolutionalNeural2020,yangFuseCLIP2026,shaoDeepFusion2020,ShaoZhengTuJiYuLSTMHeCanChaiWangLuoDeLeiDaYouYuanGanRaoShiBie2023}\\
\midrule
Interference separation, suppression, and target recovery &
Matrix factorization, multiscale convolution, adaptive masks, low-rank reconstruction, time--frequency clustering, and tensor decomposition &
Transform-domain masks isolate contaminated bins. Spatial, polarization, and waveform diversity help separate jamming from target echoes. &
Magnitude spectra and hard thresholds in matrix factorization can destroy target phase information, degrading velocity estimation and coherent integration. Joint penalties for multiple constraints are difficult to tune in complex environments. &
\cite{shenLightweightNetworkRadio2025,chenActive2023,wuUsingRangeDopplerSpectrumBased2023,liDeepLearningInterference2021,linCombined2022,lvDeepNeural2022,cenClusteringbased2023,YangShaoQiLiYongShiPinFenXiDeJianXieCaiYangGanRaoDuiKangFangFa2016,wuSeparationParameter2025,zhengPriorKnowledgeConstraints2024,hanFractionalJamming2019,duanInterferenceCountermeasure2023,gaoMainlobeDeceptive2022,geMainlobe2020,heMainlobeInterference2024,huangReweighted2020,liuMultichannel2023,PanBuNianFenBuShiLeiDaDuoYuZhangLiangFenJieKangFuHeGanRaoFangFa2024,zhangRIMformer2024}\\
\midrule
Data augmentation and related generative models &
Physics-based simulation, signal transformations, contrastive pretraining, adversarial networks, and conditional diffusion &
Physical simulation controls scene and signal parameters. Generative models can augment measurements or reconstruct missing features. &
Simulation fidelity depends on the channel and scene models. Adversarial training can be unstable, and iterative diffusion sampling can be slow. &
\cite{heInterruptedsampling2022,zhangVirtualElectromagnetic2023,crosskeyPhysicsbasedData2018,rojhaniModelBasedData2023,hassabPhysicallyinterpretableData2023,zhangDataAugmentation2023,wangRecognitionMethod2024,zhouFewshotElectromagnetic2022,leeWassersteinGenerative2020,sheRadarSpecAugmentSimple2021,wangSmallSample2021,haoContrastiveSelfsupervised2023,gaoTWRMCAEData2022,chenRFGenesis2023,fanVideo2mmPointSynthesizing2025,gaoMIMO2026,guoGenradar2025,houHybrid2026,zengSeaClutterSimulation2024,pengRadarDiffusion2026,thweMicroDopplerDiffusion2025}\newline Restoration and detection \cite{duTDAMRKNetbased2026,jiaMultipath2019,MaDiJiYuDuoTouZiZhuYiLiKuoSanMoXingDeLeiDaTuXiangHaiZaBoYiZhi2025,wuGlobal2026,zengLFHRNet2025}\\
\bottomrule
\end{tabularx}
\end{table*}

\subsubsection{Clutter Suppression}
In pulse--Doppler radar, the RD spectrum resolves echoes by delay and radial velocity. A compact target may occupy only a few cells, whereas distributed clutter can extend across many range bins. The shape of the background and its evolution across frames provide useful features for weak-target detection.

For weak targets in dynamic sea clutter, an adaptive meta-learning network uses RD features and exploits the tendency of sea clutter to concentrate along ridges in the RD plane~\cite{zhaoMeta2025}. Unsupervised reconstruction estimates the spatial arrangement of the clutter background and isolates anomalous target points. This approach substantially improved the generalization of the clutter suppressor across sea states.

In automotive radar, TriHeadDet extracts features from a range--azimuth--Doppler cube by three-dimensional convolution. On simulated and measured data, it achieved relatively high detection probabilities and low false alarm rates among the detectors evaluated~\cite{linDeepLearningBased2023}. A convolutional long short-term memory (ConvLSTM) network with channel attention uses successive RD spectra to detect small objects in traffic scenes~\cite{jiaRadarTimingRange2023}.

Measurements of birds, drones, and helicopters against sea and sky backgrounds show how pulse amplitudes, micro-Doppler signatures, and maneuver histories distinguish low-altitude, slow, small targets~\cite{DengZhenHuaHaiKongBeiJingXiaDiManXiaoMuBiaoFanTanLeiDaDuoYuDuoWeiTeZhengJianMoYuFenXi2024}. Multistatic micro-Doppler measurements also distinguish loaded from unloaded micro-drones~\cite{ritchieDroneMicroDoppler2017}. In sea clutter, wavelet denoising combined with empirical mode decomposition precedes target detection from Volterra prediction errors~\cite{xingSeaClutterVolterra2018}. Graph convolutional detectors represent spatial and temporal relationships among maritime detection cells~\cite{suMaritime2022} and use attention to weight features across frames~\cite{suRadar2024}.

Kernel density estimates from historical sea returns provide prior information for updating detection features in each frame~\cite{wuPriori2022}. Multiscale clustering separates likely targets from the samples used to estimate the local clutter mean and variance for normalization~\cite{xuAdaptiveSeaClutter2021}. In a digital array ubiquitous radar, a space--time graph Fourier transform yielded eigenvalue--Doppler features. In a quadcopter experiment over the sea, the resulting signal-to-clutter ratio exceeded that of digital beamforming followed by moving target detection by 21.59~dB~\cite{chenDigital2026}.

In through-wall radar, SVD separates wall clutter, human motion, and noise into subspaces. Coordinate attention suppresses clutter and noise, and a learned iterative shrinkage network enhances human motion features~\cite{gaoTWRMCAEData2022}. For airborne STAP, a two-dimensional CNN maps a coarse angle--Doppler profile to a high-resolution profile for covariance estimation~\cite{duanDeep}. In simulated spaceborne early warning radar, a CNN similarly refines a clutter spectrum estimated from a small training sample to construct a space--time filter~\cite{DuanKeQingLiXiangXingKunWangYongLiangylwangkjld}. In airborne digital arrays, platform speed, array orientation, and pulse repetition frequency determine the position of the clutter ridge in the space--time spectrum. In KASSPER simulations, a clutter reflectivity map constructed over multiple coherent processing intervals served to predict the range-dependent covariance~\cite{enmePage2006Multilook}.

For ship detection in synthetic aperture radar (SAR) images, YOLO-FA weights frequency components using a learned attention module~\cite{zhangFrequencyAdaptiveLearning2023}. INet uses attention to suppress clutter in marine radar images~\cite{MouXiaoGanJiYuINetDeLeiDaTuXiangZaBoYiZhiHeMuBiaoJianCeFangFa2020}. Other detectors combine amplitude, power spectra, and time--frequency images by stacking three networks~\cite{jingRadar2021}, learn a distance metric from sea returns~\cite{huangMetric2025}, or use contrastive learning in a multitask autoencoder to separate target and clutter features in heterogeneous scenes~\cite{jingRadar2022}. A dual-radar detector screens candidates at a low threshold and then tests pulse continuity and instantaneous frequency stability to reject false alarms~\cite{zhouDualRadarFusion2026}.

Across frames, ATSNet combines accumulated evidence with segmentation to detect and classify extended targets~\cite{changATSNetBased2025}. JDTFormer uses a spatiotemporal Transformer for joint detection and tracking in automotive radar~\cite{guoJDTFormer2025}. Track-MT3 uses detection and tracking queries to associate measurements with multiple targets~\cite{ChenHuiTrackMT3YiZhongJiYuTransformerDeXinXingDuoMuBiaoGenZongSuanFa2024}.

\subsubsection{Interference Recognition}
Jamming leaves distinct patterns in the RD plane. Noise jamming can raise the background over many cells. RDJCNN uses attention and dynamic network depth to classify jamming from RD spectra. Its top-1 accuracies on simulated pulse--Doppler and linear frequency modulation datasets were 98.82\% and 85.00\%, respectively~\cite{zhuRDJCNN2023}. LCO-BNN combines cross-ambiguity function contours with RD spectra in a two-stream binary classifier~\cite{wuLCOBNN2026}. Power spectra and autocorrelation sequences also distinguish frequency-modulated jamming from band-limited white noise~\cite{mendozaClassificationRadar2017}.

The STFT reveals frequency changes within and across pulses. A weighted CNN ensemble with transfer learning combines the real and imaginary parts, magnitude, and phase of the STFT to recognize deceptive jamming~\cite{lvRadarDeception2021}. Multipulse time--frequency image fusion captures changes in delay and frequency across pulses~\cite{lanMultiPulseJamming2021}. Other methods extract separability and third-order R\'enyi entropy from a smoothed pseudo-Wigner--Ville distribution~\cite{YangShaoQiJiYuShiPinTuXiangTeZhengTiQuDeLFMLeiDaYouYuanQiPianGanRaoShiBie2016} or denoise a Choi--Williams distribution with a diffusion model before classification by a Swin Transformer~\cite{shaDiffSwinT2023}. A channelized receiver supplies time--frequency spectra, high-resolution power spectra, and pulse descriptors for parallel processing~\cite{ZhaoRongQiJiYuShiPinYuFenXiDeLeiDaYouYuanGanRaoShiBieFangFaJiShiXian2023}. An improved LeNet classifier was evaluated on measured radar echoes for seven jamming types~\cite{zhaoResearchElectronic2019}.

A graph convolutional network extracts local structure from an undirected graph of STFT features, and a Transformer captures global relationships for deception jamming recognition~\cite{zhuRadarDeception2024}. With limited training data, a Siamese network compares jamming examples~\cite{shaoConvolutionalNeural2020}. FuseCLIP combines time-domain, frequency-domain, and STFT features and matches them to text prototypes of active jamming classes~\cite{yangFuseCLIP2026}.

For ISRJ, a search over rotation angles precedes the short-time fractional Fourier transform. Features of the binarized time--frequency map distinguish chopping and interleaving from smeared-spectrum jamming~\cite{YangXiaoPengJiYuDuanShiFenShuJieFuLiYeBianHuanDeJianXieCaiYangZhuanFaGanRaoBianShiFangFaFuShiPin2019}. One method for recognizing deceptive jamming extracts entropy and box-counting features from a one-dimensional projection of the bispectrum~\cite{YangXingYuJiYuShuangPuFenXiDeLeiDaYouYuanQiPianGanRaoShiBie2018,ZhouHongPing2022}. Bayesian fusion of bispectral features distinguishes range, velocity, and combined range--velocity pull-off jamming~\cite{zhouBayesBispectrum2021}.

A wavelet scattering network extracts multiscale features for ensemble classification of deception jamming in ultra-wideband detectors under additive noise~\cite{wangApplicationWavelet2024}. For radar waveform identification, continuous wavelet coefficients can serve as images or yield higher order statistics~\cite{walenczykowskaRadarSignalRecognition2022}. DTFTCNet learns a time--frequency representation for modulation recognition and requires no explicit transform at inference~\cite{xuDTFTCNetRadarModulation2023}. RCMNet combines raw in-phase and quadrature samples with amplitude and phase features to recognize low-probability-of-intercept waveforms at low SNR~\cite{yanRecognitionLPI2025}.

For active jamming against linear frequency modulation radar, simulations compared decision trees, neural networks, and a decision-tree support vector machine using time- and frequency-domain features~\cite{gaoSimulationResearch2019}. Singular spectrum analysis has also been used to identify DRFM velocity deception~\cite{DingShaoHuJiYuSSADeDRFMSuDuQiPianGanRaoShiBie20200413,ZhouHongPing2022}. For passive decoys, a fusion network combines interpretable radar cross-section features with learned features across frequencies to distinguish ships from corner reflectors~\cite{lvAgileFrequency2024}.

Residual and long short-term memory networks can process parallel feature streams~\cite{JiangZhengYunJiYuBingLianShenDuXueXiWangLuoDeLeiDaYouYuanGanRaoZhiNengShiBieFangFaFuShiPin2021} or classify raw time series of noise jamming~\cite{ShaoZhengTuJiYuLSTMHeCanChaiWangLuoDeLeiDaYouYuanGanRaoShiBie2023}. A two-branch CNN fuses time samples and STFT images~\cite{shaoDeepFusion2020}. For compound jamming, STFT features supplement time- and frequency-domain statistics~\cite{chenRadar2024}, while a multilabel network identifies simultaneous components~\cite{lvMultilabel2024}. Peng \emph{et~al.}~\cite{ruihuiIntelligentRecognitionInformation2024} combined YOLOv5 with statistical refinement to classify jamming and estimate carrier frequency, relative delay, and Doppler shift.

\subsubsection{Interference Separation and Suppression}
Strong noise jamming or deceptive jamming highly coherent with the target can completely mask weak echoes. A key approach to recovering target returns exploits differences in the physical structure of multidimensional transform-domain representations. These differences allow time-domain cancellation to be recast as mask estimation or blind source separation in feature space.

Unsupervised clustering locates contaminated bins in SAR time--frequency spectra for notch filtering~\cite{cenClusteringbased2023}. For smart noise jamming, a fourth-order moment determines the fractional Fourier transform angle, and a narrowband filter extracts the target in the transformed domain~\cite{hanFractionalJamming2019}. For ISRJ, time--frequency analysis after mixing guides bandpass filter selection~\cite{YangShaoQiLiYongShiPinFenXiDeJianXieCaiYangGanRaoDuiKangFangFa2016}, while dechirping followed by STFT and binarization isolates target components~\cite{duanInterferenceCountermeasure2023}. AE-YOLOv8 segments overlapping ISRJ components before a multiple-difference algorithm estimates their parameters~\cite{wuSeparationParameter2025}.

An alternative is to recover target parameters directly. A network trained with focal loss detected targets and estimated range and velocity from RD spectra under mainlobe ISRJ. In simulations at an SNR of $-20$~dB, a signal-to-jamming ratio of at least $-20$~dB, and a false alarm probability of $10^{-4}$, the detection probability exceeded 80\%~\cite{wuUsingRangeDopplerSpectrumBased2023}. A second method locates jammed echoes on STFT images and uses a CNN to estimate the true target range and velocity~\cite{lvDeepNeural2022}.

When only SAR amplitude images are available, PMNet uses a feature decomposition module inspired by nonnegative matrix factorization to separate interference from the image background~\cite{shenLightweightNetworkRadio2025}. PKCNet protects uncontaminated time--frequency regions while reconstructing low-rank SAR features~\cite{zhengPriorKnowledgeConstraints2024}. Reweighted factorization of a multiview tensor exploits range, azimuth, and spatial information to mitigate both narrowband and wideband interference~\cite{huangReweighted2020}.

In colocated MIMO radar with frequency offsets, joint matrix diagonalization separates deceptive jammers and targets after matched filtering~\cite{gaoMainlobeDeceptive2022}. Multichannel polarimetric radar exploits polarization diversity through independent component analysis~\cite{geMainlobe2020}. TF-RobustICA maximizes absolute kurtosis in the time--frequency domain to separate mainlobe interference from target echoes~\cite{heMainlobeInterference2024}. In distributed radar, a canonical decomposition of a polarization--space--time tensor separates signal components. Multisite consistency of target position and velocity then helps reject deceptive returns~\cite{PanBuNianFenBuShiLeiDaDuoYuZhangLiangFenJieKangFuHeGanRaoFangFa2024}.

A CNN can estimate adaptive array weights from signals affected by combined jamming and random gain and phase errors~\cite{linCombined2022}. A multiscale residual autoencoder reconstructs echoes in the presence of previously unseen jamming~\cite{chenActive2023}. For multisensor signal separation, a parallel architecture combines a time-domain recurrent branch with complex spectral masking to extract waveforms from a common source~\cite{liuMultichannel2023}. In FMCW radar, a fully convolutional network suppresses interference in STFT maps of the beat signal~\cite{liDeepLearningInterference2021}. RIMformer processes time-domain intermediate-frequency samples using self-attention for long-range dependencies and convolution for local features~\cite{zhangRIMformer2024}.

Studies of mutual interference in automotive radar have examined both amplitude recovery and phase preservation. Rock \emph{et al.}~\cite{enmeRock2020RealWorld} and Klemp \emph{et al.}~\cite{enmeKlemp2023EndToEnd} superimposed simulated interference on measured scenes to evaluate CNN-based denoising and joint time-domain interference detection and mitigation, respectively. Rameez \emph{et al.}~\cite{ad26RameezComparison} compared CNNs and autoencoders in the time and RD domains. Their RD autoencoder improved the SINR by approximately 15~dB, compared with 5~dB for the RD CNN and both time-domain models. Phase errors affect angle estimation in digital arrays. In particular, channel phase errors introduced during separation distort the phase relationships in the array manifold and degrade direction-of-arrival estimation. Fuchs \emph{et al.}~\cite{fuchsMultiantennaRadarSignal2025} jointly evaluated phase reconstruction and direction-of-arrival estimation after interference mitigation. Oswald \emph{et al.}~\cite{r5bOswald2023AngleEquivariant} examined how a network processes array signals as the angle of incidence changes, providing a basis for assessing generalization across arrival directions.

Transform-domain feature separation increases the probability of successful interference suppression but presents two engineering challenges. First, matrix factorization methods that use magnitude spectra or threshold masks can discard or distort signal phase during cancellation. This loss impairs coherent radar functions such as velocity estimation and coherent space--time integration. Second, multidimensional tensor decomposition and higher order time--frequency transforms are computationally intensive. Joint penalties for multiple constraints, such as weighted low-rank and sparsity penalties, are also highly sensitive to hyperparameters. These factors complicate deployment in real-time countermeasure systems.

\subsubsection{Physics-Based Data Augmentation}
\begin{figure*}[!t]
\centering
\includegraphics[width=.84\textwidth]{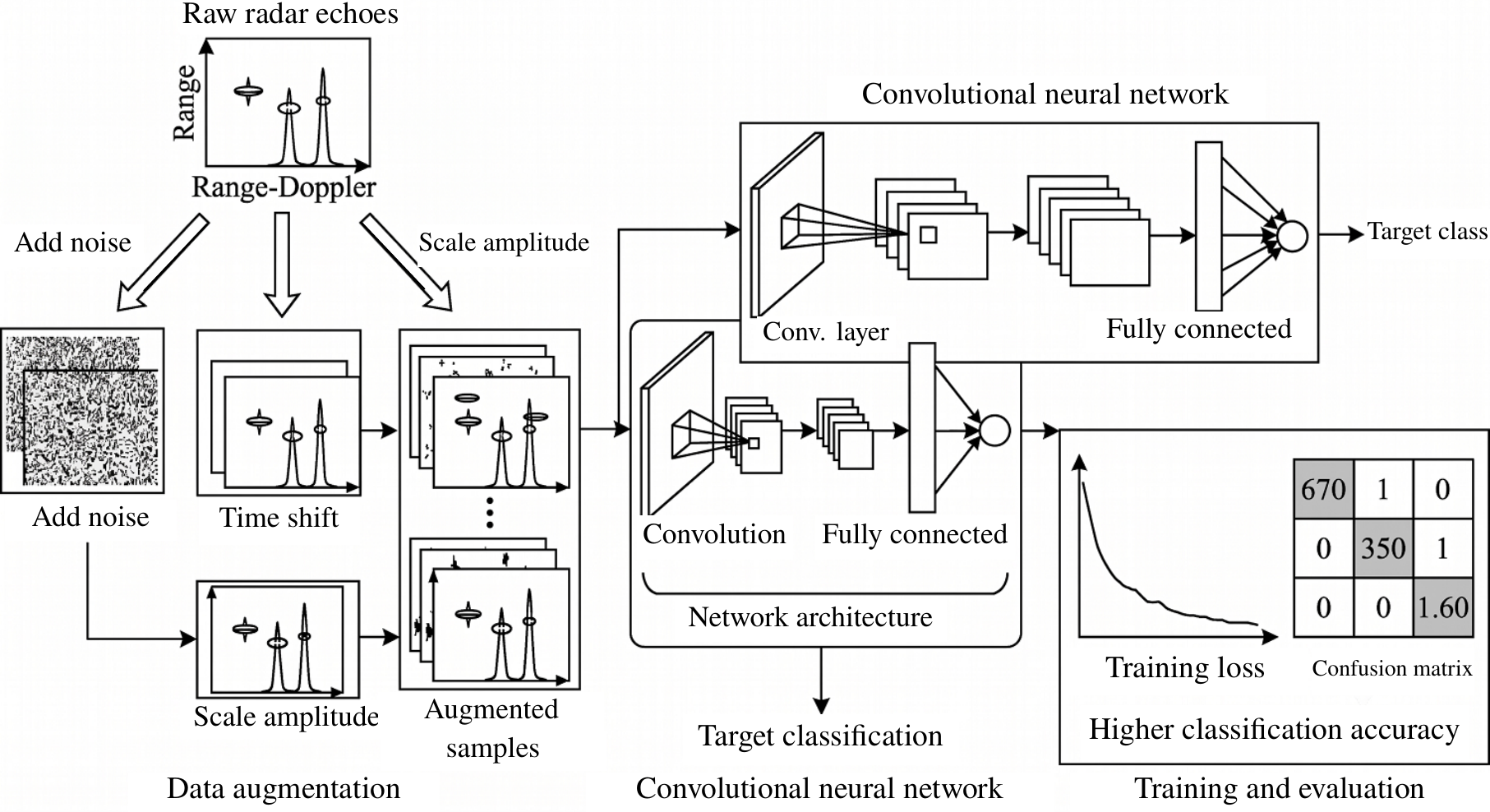}
\caption{Network training with data augmentation.}
\label{DataAugu}
\end{figure*}

Labeled radar measurements are scarce, and trial and error in operational electromagnetic environments carries substantial risk. Physics-based preprocessing and self-supervised learning help models generalize under these conditions. As illustrated in Fig.~\ref{DataAugu}, the training process incorporates electromagnetic laws and bounds derived from deterministic physical models as priors, improving generalization when few samples are available.

Physical simulation provides training pairs with known signal and interference components. For interrupted-sampling repeater jamming, He \emph{et~al.}~\cite{heInterruptedsampling2022} randomized the transmit pulse width and bandwidth, target range, jamming mode, slice width ratio, and noise and jamming levels. They evaluated MSMD-Net in Monte Carlo simulations. For drone identification, a virtual propagation environment generated spectrograms of radio emissions from unmanned aerial vehicles (UAVs)~\cite{zhangVirtualElectromagnetic2023}. In high-frequency three-dimensional radar, inserting target signatures measured under clutter-free conditions into cluttered scenes preserved the sensor geometry~\cite{crosskeyPhysicsbasedData2018}. For binary classification of UAV motor count with a 77-GHz FMCW radar, a CNN trained on simulated micro-Doppler signatures achieved 78.68\% accuracy, compared with 66.18\% for conventional augmentation of a limited set of measurements~\cite{rojhaniModelBasedData2023}. Other transformations varied the viewing angle and range of hand gestures~\cite{hassabPhysicallyinterpretableData2023} or combined multichannel micro-Doppler profiles to account for the direction of human motion in through-wall radar~\cite{gaoMIMO2026}.

The role of physical information differs across generative models. In sea clutter simulation, predicted scattering and spectral parameters drive a spatially and temporally correlated $K$-distributed clutter model~\cite{zengSeaClutterSimulation2024}. For skywave over-the-horizon radar, an auxiliary-classifier variational autoencoder combined with a generative adversarial network (GAN) synthesized sea and land clutter to balance the training classes. Signal statistics served to evaluate the generated samples~\cite{zhangDataAugmentation2023}. Other studies used Wasserstein GANs to synthesize weather radar images~\cite{leeWassersteinGenerative2020} and compared a GAN with a diffusion model for generating micro-Doppler data from cyclists~\cite{thweMicroDopplerDiffusion2025}.

The conditioning input determines which aspects of the radar scene a model can reproduce. GenRadar conditions a diffusion decoder on a fused multiradar scene to generate range--azimuth maps~\cite{guoGenradar2025}. In weather radar, a conditional diffusion model used S-band reflectivity to generate reflectivity maps resembling those of an X-band phased array~\cite{pengRadarDiffusion2026}. RF Genesis combines ray tracing and cross-modal diffusion to synthesize millimeter-wave observations of unseen scenes~\cite{chenRFGenesis2023}. Video2mmPoint derives point clouds and Doppler features from video sequences~\cite{fanVideo2mmPointSynthesizing2025}. In related restoration tasks, diffusion networks suppressed sea clutter in radar images~\cite{duTDAMRKNetbased2026,MaDiJiYuDuoTouZiZhuYiLiKuoSanMoXingDeLeiDaTuXiangHaiZaBoYiZhi2025}, and adversarial networks reduced multipath ghosts~\cite{jiaMultipath2019} or aided resolution enhancement~\cite{zengLFHRNet2025} in through-wall imaging. A complex-valued GAN extracted amplitude and phase features for radar target detection~\cite{wuGlobal2026}.

For modulation recognition, ambiguity function contours guided adversarial augmentation of radar signals~\cite{wangRecognitionMethod2024}. Similarity screening and spatiotemporal flipping improved few-shot electromagnetic signal classification~\cite{zhouFewshotElectromagnetic2022}. RadarSpecAugment applies time shifts, frequency perturbations, and frequency shifts to human motion spectrograms~\cite{sheRadarSpecAugmentSimple2021}. One-dimensional signals can also be augmented by time reversal, amplitude inversion, scaling, and noise perturbation~\cite{wangSmallSample2021}. In contrastive learning, augmentation defines which changes should preserve the feature representation. Examples include bit-pulse selection and construction of signal pairs for clustering communication emitters~\cite{haoContrastiveSelfsupervised2023} and amplitude distortion for self-supervised pretraining in radar modulation recognition~\cite{houHybrid2026}.

\subsection{Physically Constrained Networks}
Data-driven deep networks commonly use mean squared error (MSE) or cross-entropy as the overall training loss. Radar systems, in turn, are typically designed to maximize the probability of detection or the receiver SINR. A principal approach to enforcing physical consistency converts radar performance metrics or physical properties into differentiable penalties and incorporates them into the training loss. Table~\ref{TableC2} compares the advantages and limitations of these constraints.

\begin{table*}[!t]
\caption{Physical Constraints in Radar Signal Processing Networks}
\label{TableC2}
\centering
\footnotesize
\setlength{\tabcolsep}{4pt}
\renewcommand{\arraystretch}{1.15}
\begin{tabularx}{\textwidth}{@{}>{\raggedright\arraybackslash}p{.135\textwidth}YYY>{\raggedright\arraybackslash}p{.10\textwidth}@{}}
\toprule
\textbf{Constraint class} & \textbf{Metrics or methods} & \textbf{Advantages} & \textbf{Limitations} & \textbf{References}\\
\midrule
Physical performance metrics &
SINR, detection probability, sidelobe levels, and beampattern matching error &
Directly optimizes key radar performance metrics and reflects operational detection requirements more closely than MSE. &
Nonconvex metrics such as SINR complicate the loss surface and can trap training in local optima. High-dimensional computations increase training costs. &
\cite{jiaJoint2025,zhangFUASnet2024,huDesigning2021,zhengMIMO2023,jiangJoint2022,LiuDeShun2024}\\
\midrule
Signal structure &
Low rank, sparsity, constant modulus, spectral consistency, and covariance relaxation &
Physical priors narrow the solution space and preserve the structure of target returns during interference suppression. &
Soft constraints may leave physical conditions partially unsatisfied. Multiobjective optimization is sensitive to the regularization weights. &
\cite{zhengPriorKnowledgeConstraints2024,zhongConstant2023,wangDeep2025,zhangConstant2020,ZhangYingKui2022,zhuSea2022,zhongMIMO2021}\\
\midrule
Manifold constraints &
Complex circle manifold, Riemannian descent, and divergence-based objectives on statistical manifolds &
Reformulating a hard constraint such as constant modulus as unconstrained optimization on a manifold avoids relaxation error and ensures physical feasibility. &
Complex derivations and specialized layer operations complicate network design and increase the cost of forward inference. &
\cite{zhongMIMO2024,qiuLearningenhanced2025,jiaRiemannian2025}\\
\bottomrule
\end{tabularx}
\end{table*}

\subsubsection{Constraints on Physical Performance Metrics}
Direct optimization of radar performance metrics links the loss to the receiver output. For mainlobe deceptive jamming, Jia \emph{et~al.}~\cite{jiaJoint2025} used a deep transfer Siamese network to design paired transmit waveforms and receive filters without labeled training samples. Their objective combines autocorrelation sidelobes, cross-correlation, residual interference, and mismatched filtering loss
\begin{equation}\label{20}
\begin{aligned}
\min_{\mathbf{S},\mathbf{H}}\,
\mathcal{L}_{\mathrm{phy}}(\mathbf{S},\mathbf{H})
={}&\frac{\eta_1}{N_tN_rL}p_{\mathrm{AISL}}+\eta_2p_{\mathrm{APSL}}\\
&+\eta_3p_{\mathrm{CPL}}+\frac{\eta_4}{N_t^2N_rL}p_{\mathrm{CIL}}\\
&+\frac{\eta_5}{N_tN_rL}p_{\mathrm{IIL}}+\eta_6p_{\mathrm{IPL}}\\
&+\eta_7p_{\mathrm{MFL}} .
\end{aligned}
\end{equation}
Here, $\mathbf{S}$ and $\mathbf{H}$ are the transmit waveform and receive filter matrices. The terms $p_{\mathrm{AISL}}$ and $p_{\mathrm{APSL}}$ denote the integrated and peak autocorrelation sidelobe levels, and $p_{\mathrm{CIL}}$ and $p_{\mathrm{CPL}}$ denote the integrated and peak cross-correlation levels. The terms $p_{\mathrm{IIL}}$ and $p_{\mathrm{IPL}}$ measure the integrated and peak levels of the jamming echo after mismatched filtering. The term $p_{\mathrm{MFL}}$ penalizes differences between the peak outputs of the matched and mismatched filters. The weights $\eta_1,\ldots,\eta_7$ set the tradeoff among these criteria.

\begin{figure*}[!t]
\centering
\includegraphics[width=.99\textwidth]{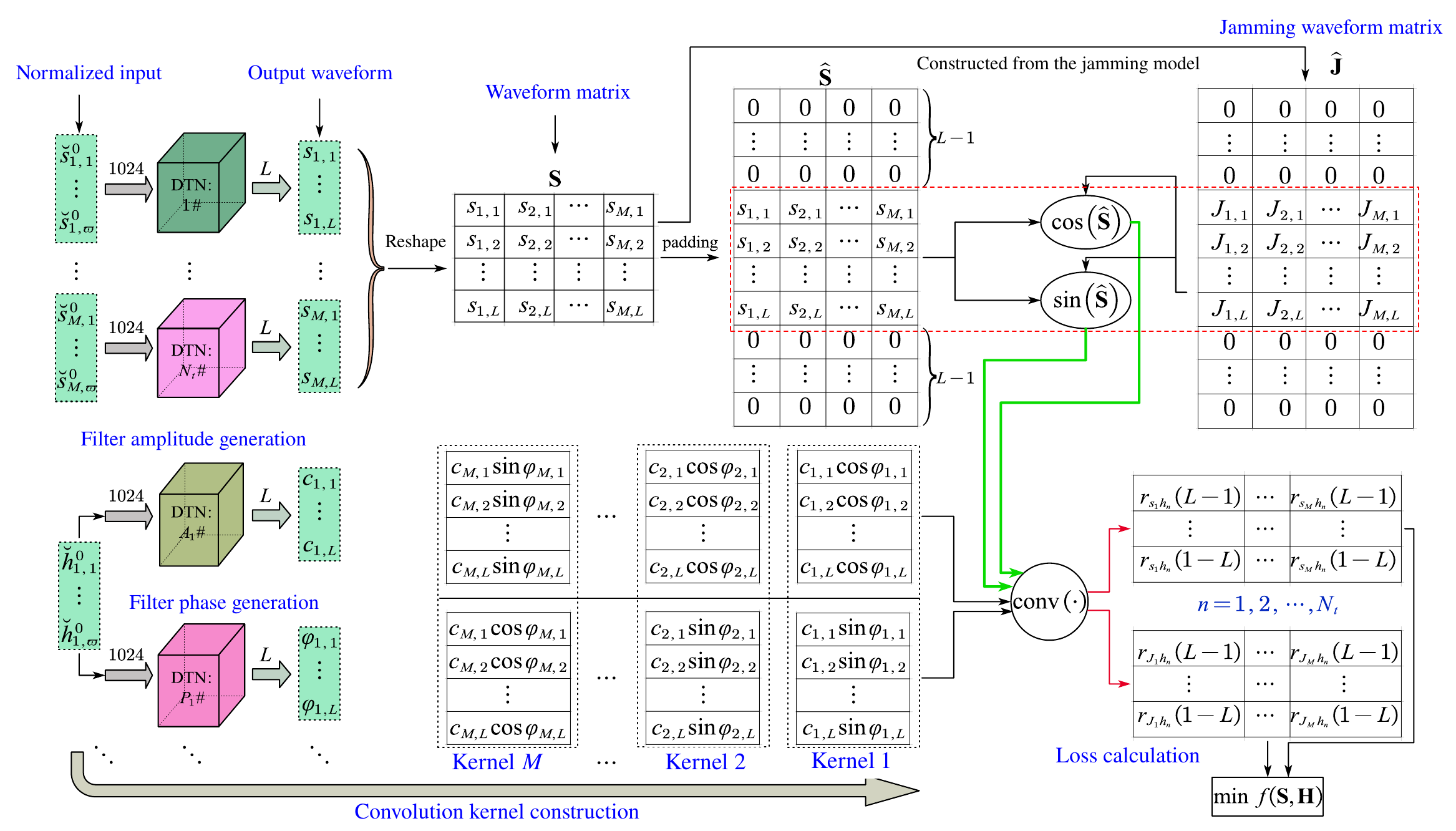}
\caption{Network training with physical performance metrics in the loss function~\cite{jiaJoint2025}.}
\label{JiaFigure1}
\end{figure*}

\begin{figure*}[!t]
\centering
\subfloat[Transmit waveform autocorrelation.]{\includegraphics[width=.465\textwidth]{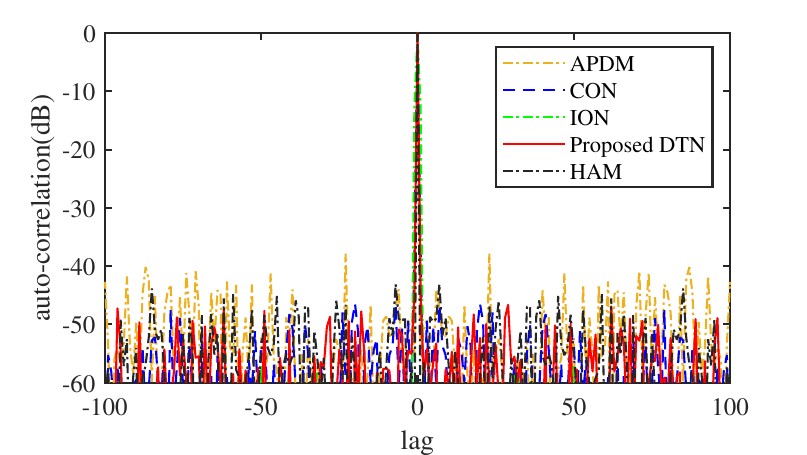}}\hfil
\subfloat[Interference suppression with the designed waveform.]{\includegraphics[width=.465\textwidth]{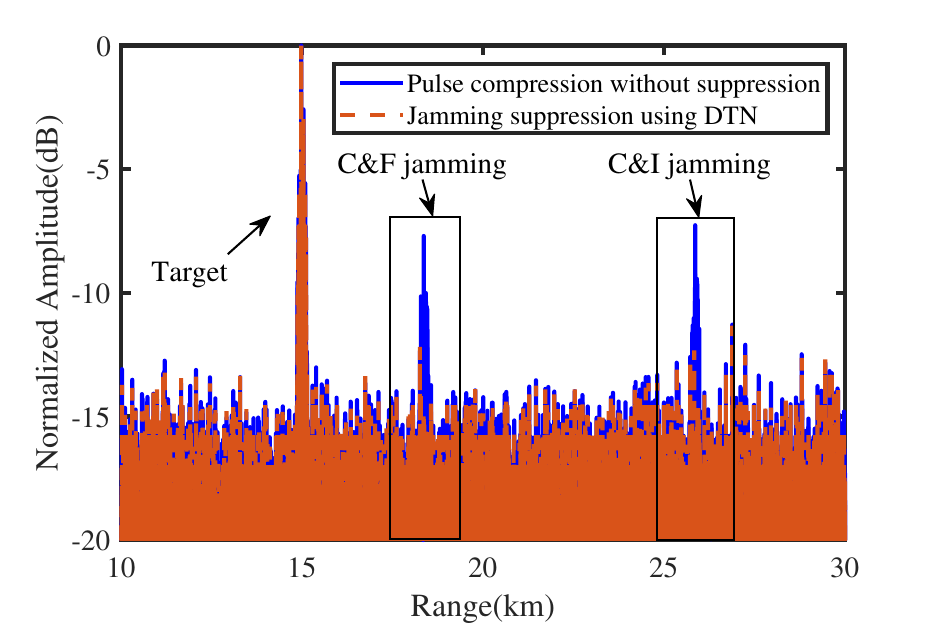}}
\caption{Interference suppression using a network constrained by physical performance metrics~\cite{jiaJoint2025}.}
\label{fig:spec-eq}
\end{figure*}

Fig.~\ref{JiaFigure1} shows the Siamese network and the construction of the waveform loss in~\cite{jiaJoint2025}. Fig.~\ref{fig:spec-eq} compares autocorrelation and interference suppression for the MIMO waveforms studied in~\cite{jiaJoint2025}. As indicated by~\eqref{eq:added-ambiguity}, autocorrelation sidelobes quantify the interference that a strong echo produces in neighboring delay cells after matched filtering of the same waveform. Cross-correlation sidelobes quantify leakage from other transmit waveforms into the matched filter output of the current branch. Using physical performance metrics as the loss enabled the constrained network to suppress interference effectively.

For mutual interference in FMCW radar, FUAS-Net combines a reconstruction MSE with an inverse interference suppression ratio term during unsupervised training~\cite{zhangFUASnet2024}. For MIMO radar waveform design, a comprehensive optimization network minimizes a weighted combination of autocorrelation and cross-correlation metrics under a constant-modulus constraint~\cite{huDesigning2021}. In multipath environments, a residual network optimizes waveform phases to increase the receiver SINR~\cite{zhengMIMO2023}. Jiang \emph{et~al.}~\cite{jiangJoint2022} trained a waveform generator and detector alternately or simultaneously, incorporating peak-to-average power and spectral compatibility constraints. For FDA--MIMO radar, a beampattern matching loss shaped the transmit energy distribution to reduce the probability of interception, while the receive beamformer placed nulls at the interference locations~\cite{LiuDeShun2024}.

\subsubsection{Signal Structure}
Radar observations often exhibit sparsity, low rank, or a constant envelope. Encoding these properties as regularization terms narrows the hypothesis space of deep networks.

If a measured matrix admits a decomposition $\mathbf{X}=\mathbf{X}_{\mathrm{clean}}+\mathbf{J}_{\mathrm{inf}}$ into a low-rank signal and sparse interference, principal component pursuit~\cite{candesRPCA2011} minimizes the objective
\begin{equation}\label{eq:rank}
\mathcal{L}_{\mathrm{rank}}
=\|\mathbf{X}_{\mathrm{clean}}\|_*+\gamma\|\mathbf{J}_{\mathrm{inf}}\|_1 .
\end{equation}
Here $\|\cdot\|_*$ is the nuclear norm, $\|\cdot\|_1$ is the entrywise $\ell_1$ norm, and $\gamma>0$ controls the sparsity penalty. For pulsed radio-frequency interference in SAR, the prior knowledge constraints network (PKCNet)~\cite{zhengPriorKnowledgeConstraints2024} uses these structural priors in supervised reconstruction. Its loss combines squared and absolute reconstruction errors with the absolute difference between the nuclear norms of the recovered and reference spectrograms.

For constant-modulus MIMO radar waveforms, a two-loop network updates the waveform in the outer loop and refines it with a residual network in the inner loop~\cite{zhongConstant2023}. A peak sidelobe constraint controls the largest autocorrelation and cross-correlation sidelobes~\cite{wangDeep2025}. A residual network also matched a desired transmit beampattern while suppressing cross-correlation sidelobes~\cite{zhangConstant2020}. When prior clutter data were incomplete, a cascaded method filled in the missing values and used reinforcement learning to maximize the signal-to-clutter-plus-noise ratio under constant-modulus and similarity constraints~\cite{ZhangYingKui2022}. A separate design combined a low-sidelobe, constant-modulus waveform obtained by deep learning with a covariance matrix obtained by semidefinite relaxation~\cite{zhongMIMO2021}.

For sea clutter prediction, Zhu \emph{et~al.}~\cite{zhuSea2022} combined the time-domain prediction error with a power spectral density (PSD) penalty. Up to normalization, the spectral term is
\begin{equation}\label{eq_psd}
\mathcal{L}_{\mathrm{PSD}}
=\|\operatorname{PSD}(\mathbf{s})-\operatorname{PSD}(\hat{\mathbf{s}})\|_2^2 .
\end{equation}
Here, $\mathbf{s}$ and $\hat{\mathbf{s}}$ denote the measured and predicted clutter sequences. Joint prediction of the real and imaginary components reduced phase error, and the spectral term further improved prediction accuracy. The receiver subtracts the predicted clutter from the range-compressed echo.

\subsubsection{Geometric Manifold Constraints}
Conventional regularization penalties impose soft constraints, and network outputs may only partially satisfy physical requirements. Geometric manifold methods enforce hard physical constraints. A learned complex circle manifold network formulates waveform design as an unconstrained quadratic fractional program on the complex circle manifold~\cite{zhongMIMO2024}. Network layers based on Riemannian gradient descent avoid the relaxation step in conventional methods and enforce constant modulus exactly. For ISRJ suppression, learning-enhanced Riemannian gradient descent converts a constrained Euclidean problem into an unconstrained problem on a Riemannian manifold, allowing joint adaptive updates of the waveform and filter~\cite{qiuLearningenhanced2025}.

Information geometry also provides objectives for network optimization. In MIMO radar simulations with mainlobe jamming and non-Gaussian clutter, a Riemannian gradient deep network jointly optimized transmit waveforms and receive filters. The objective combined Kullback--Leibler (KL) divergence between target and clutter distributions with a jamming suppression term~\cite{jiaRiemannian2025}.

\subsection{Characteristics and Limitations of PGRC-Net}
By incorporating physical priors into the input or the loss, PGRC-Net provides a basic form of explainable AI for radar. It offers two main advantages.
\begin{enumerate}
\item \emph{Design flexibility.} Preprocessing operators and regularization penalties are typically independent of the underlying network topology. Researchers can therefore adapt existing visual or temporal feature extractors, including CNNs and Transformers, to specific radar tasks through fine-tuning.
\item \emph{Improved generalization.} Physical constraints narrow the hypothesis space. With limited labeled data, these constraints help estimates conform to basic physical laws and reduce the risk of failure in complex, unfamiliar environments.
\end{enumerate}
Three limitations affect practical deployment.
\begin{enumerate}
\item \emph{Information loss during feature transformation.} Rank truncation and time--frequency analysis of magnitude-only data are not fully invertible and can discard phase information essential to coherent radar processing. Poorly chosen transform parameters may also create artifacts that the network interprets as genuine electromagnetic features.
\item \emph{Difficulty of loss optimization.} Multiple physical penalties can produce conflicting gradients in multiobjective optimization. Hyperparameter selection involves complex Pareto tradeoffs. Weak constraints may fail to correct physically inadmissible outputs, whereas excessively strong constraints can distort gradients or trap training in locally suboptimal solutions.
\item \emph{Risks of soft constraints.} Apart from specific manifold mappings, most regularization-based physical models approximate the governing equations only in a statistical sense. The resulting uncertainty in constraint satisfaction remains a potential risk.
\end{enumerate}

\section{C-II\quad Model-Driven Learning and Algorithm Unrolling Networks}

MDAU-Net integrates physical models with data-driven learning to make the \emph{inference process} interpretable in radar signal processing. It parameterizes a deterministic iterative optimization algorithm so that the network topology reproduces the structure of the underlying physics-based algorithm.

Many inverse problems in radar interference and clutter suppression, including sparse array beamforming, clutter suppression, and waveform design, admit a regularized optimization formulation
\begin{equation}\label{eq:opt}
  \hat{\mathbf{x}}=\underset{\mathbf{x}}{\arg\min}\,
  \bigl\{\|\mathbf{y}-\mathbf{A}\mathbf{x}\|_2^2+\lambda\mathcal{R}(\mathbf{x})\bigr\}.
\end{equation}
For a digital array, the measurement matrix $\mathbf{A}$ depends on the transmission scheme and the receive channel configuration. Waveform diversity processing requires a model of the relationship between coding and matched filtering. FDA processing must retain the phase shift due to propagation delay at each carrier frequency. In colocated MIMO processing, the transmit and receive steering vectors must follow the actual channel order. Given the estimate $\mathbf{x}^{(k)}$ at layer $k$, the residual $\mathbf{y}-\mathbf{A}\mathbf{x}^{(k)}$ can be resolved by waveform, carrier frequency, or transmit--receive channel pair.

Conventional iterative solvers often use an update of the form $\mathbf{x}^{(k+1)}=\Phi(\mathbf{x}^{(k)};\mu,\lambda)$. MDAU-Net unrolls each update into a network layer, with the number of iterations determining the network depth. Algorithm hyperparameters, such as the step size $\mu$ and shrinkage threshold $\lambda$, become trainable network parameters. Each step of the forward pass thus corresponds to a specific physical operation, making inference both computationally efficient and interpretable.

\subsection{Deep Unrolling of Optimization Algorithms}

Radar signal processing often involves nonconvex constraints and the inversion of large matrices. Deep unrolling maps algorithms for sparse recovery, manifold optimization, and dual multiplier updates onto network architectures. Table~\ref{tab:unroll} summarizes the properties and radar applications of commonly unrolled operators.

\begin{table*}[!t]
\centering
\caption{Deep Unrolling of Optimization Algorithms for Radar Signal Processing}
\label{tab:unroll}
\footnotesize
\setlength{\tabcolsep}{3.2pt}
\renewcommand{\arraystretch}{1.22}
\begin{tabularx}{\textwidth}{@{}>{\raggedright\arraybackslash}p{.149\textwidth}>{\raggedright\arraybackslash}p{.177\textwidth}YY>{\raggedright\arraybackslash}p{.104\textwidth}@{}}
\toprule
\textbf{Underlying method} & \textbf{Radar task} & \textbf{Advantages} & \textbf{Limitations} & \textbf{References}\\
\midrule
Proximal gradients and sparse inference & Target detection, interference mitigation, and direction finding & Unrolling exposes the shrinkage thresholds, step sizes, or sparse model parameters at each stage. & Recovery depends on the sparsity model and the training distribution. & \cite{overdevestNeurallyAugmentedDeep2024,zhangClutterSuppression2024,yang2DLearned2021,biSeaSmallTarget2025}\newline Bayesian methods \cite{gaoUnsupervisedLearning2026,gongNestedArrayUnfolding2023}\\
\midrule
Alternating direction method of multipliers & Clutter estimation, array calibration, and receive beamforming & Splits coupled constraints into subproblems and allows the network to learn iteration parameters. & Alternating updates increase memory use when intermediate matrices are large. & \cite{zouAirborneRadar2023,huangBistaticClutterUnfold2024,ZhuHanGui2022,wangDeepUnfolded2025,gongADMMnetBeamforming2023,maFastUnfoldNet2026}\\
\midrule
Projected gradient descent & Transmit beampatterns and related wireless designs & Retraction preserves constant modulus in waveform design. A fixed network depth enables fast inference. & Shallow networks may approximate the projection operator inaccurately under complex nonconvex physical constraints. & \cite{metwalyMIMO2024,heUnsupervised2022,nguyenDeepUnfoldingHybrid2023}\\
\midrule
Riemannian gradient descent & Constant-modulus waveform design and interference suppression & Enforces manifold constraints such as constant modulus and recasts nonconvex constrained problems as unconstrained problems on a manifold. & Deriving tangent-space gradients is relatively involved and requires dedicated network layers for the mappings. & \cite{zhaoMIMO2024,jiaRiemannian2025,qiuLearningenhanced2025}\\
\midrule
Hybrid model- and data-driven methods & Model errors, array calibration, and target state estimation & Learned modules refine estimates from physical models or fuse estimates from several motion models. & Heterogeneous modules can be difficult to optimize jointly. & \cite{zouDUCGSTAPMethod2022,puRPCAAENetClutter2024,xuLateralManeuver2024,yangInteractiveMultiple2024,YangYiChengYiZhongJiYuShenDuXueXiDeDuoZhuangTaiRongHeJiDongMuBiaoGenZongSuanFaFuShiPin2025,zhuArrayErrorSelfCalibration2025}\\
\midrule
Complex-valued neural networks & Target detection, signal classification, beamforming, and covariance estimation & Jointly process amplitude and phase in coherent array measurements. & Complex operations increase computation. Activation design must account for complex differentiation. & \cite{wangUCCNNUshapedComplex2025,xuEndtoendSeaClutter2025,wuComplexConvolutionalNeural2024,fuchsMultiantennaRadarSignal2025,kangClutter2023,dengComplexvalued2025,mengMultilabelRadar2023,wangOvercomingDataScarcity2025,zhangComplexvalued2017,zhangFastComplexValued2021}\\
\midrule
Factorizations and structured modules & Filtering, clutter prediction, direction finding, and STAP & Structured filters and matrix or tensor operations encode prior knowledge of signal structure. & Magnitude-only processing discards phase. Tensor methods depend on rank selection. & \cite{biswasCVSincNetLearningComplex2023,biswasPLFNetsInterpretableComplexvalued2024,shenLightweightNetworkRadio2025,liaoSpacetimeAdaptiveProcessing2025,liSea2025,wangInterferenceSuppression2023,zhengDeepTensor2024,qiuNonlinear2026}\\
\bottomrule
\end{tabularx}
\end{table*}

First-order proximal gradient methods exploit the sparsity of targets or interference. In automotive radar, a gated recurrent unit predicted the parameters of the next layer of an unrolled fast iterative shrinkage-thresholding algorithm (FISTA), accelerating convergence~\cite{overdevestNeurallyAugmentedDeep2024}. A joint sparse recovery network learned FISTA parameters from paired data to detect small, slow targets in strong clutter~\cite{zhangClutterSuppression2024}. Related methods used learned proximal updates for two-dimensional sparse matrix recovery~\cite{yang2DLearned2021} and tensor-based FISTA layers for small-target detection at sea~\cite{biSeaSmallTarget2025}.

Sparse Bayesian inference also lends itself to unrolling. In FMCW radar, an unrolled unitary approximate message passing encoder estimated sparse target components, and a vision Transformer reconstructed the signal for unsupervised training~\cite{gaoUnsupervisedLearning2026}. For nested arrays, an unfolded sparse Bayesian network alternated between spatial spectrum estimation and grid offset correction to estimate off-grid directions of arrival~\cite{gongNestedArrayUnfolding2023}. A conventional tensor-based method reduced the computational cost of three-dimensional sparse Bayesian STAP by replacing a large matrix problem with several smaller ones~\cite{CuiNingJiYuZhangLiangJieGouDeKuaiSuSanWeiXiShuBeiYeSiXueXiSTAPFangFaFuShiPin2021}.

In FMCW radar, one separation method exploits the low-rank Hankel structure of the dechirped target signal and the local sparsity of mutual interference. Its evaluation included distributed raindrop echoes~\cite{wangInterference2022}. An evaluation of unrolled iterative shrinkage for mutual interference mitigation used both simulated data and measurements from a MIMO radar employing Doppler-division multiple access~\cite{overdevestNeurallyAugmentedDeep2024}.

Unrolled ADMM accommodates coupled constraints on multiple variables. In airborne radar, a sparse recovery network based on ADMM and a CNN jointly estimated the space--time clutter spectrum from a few training range cells~\cite{zouAirborneRadar2023}. A second network estimated both the spectrum and array errors~\cite{ZhuHanGui2022}. Unrolling atomic norm minimization reduced the iteration count for bistatic airborne clutter suppression~\cite{huangBistaticClutterUnfold2024} and enabled estimation of clutter-plus-noise covariance and STAP weights~\cite{wangDeepUnfolded2025}. In beamforming, an unrolled ADMM network recovered the jamming subspace under target misalignment~\cite{gongADMMnetBeamforming2023}. In sparse phased-MIMO radar, Ma \emph{et~al.}~\cite{maFastUnfoldNet2026} unrolled ADMM to synthesize multiple receive beams simultaneously, with constraints on sidelobe levels and nulls in specified interference sectors.

Projected gradient descent addresses problems with a prescribed feasible set. For MIMO radar transmit beampattern synthesis, Metwaly \emph{et al.}~\cite{metwalyMIMO2024} mapped each iteration of the projection--descent--retraction algorithm to a layer of a feedforward network. The network learns the initialization and descent direction. The retraction in each layer restores the constant modulus of the transmit waveform. In wireless communications, unrolled projected gradient networks learned projections for coupled constraints~\cite{heUnsupervised2022} and accelerated analog precoder design for terahertz MIMO hybrid beamforming~\cite{nguyenDeepUnfoldingHybrid2023}.

\begin{figure*}[!t]
\centering
\includegraphics[width=\textwidth]{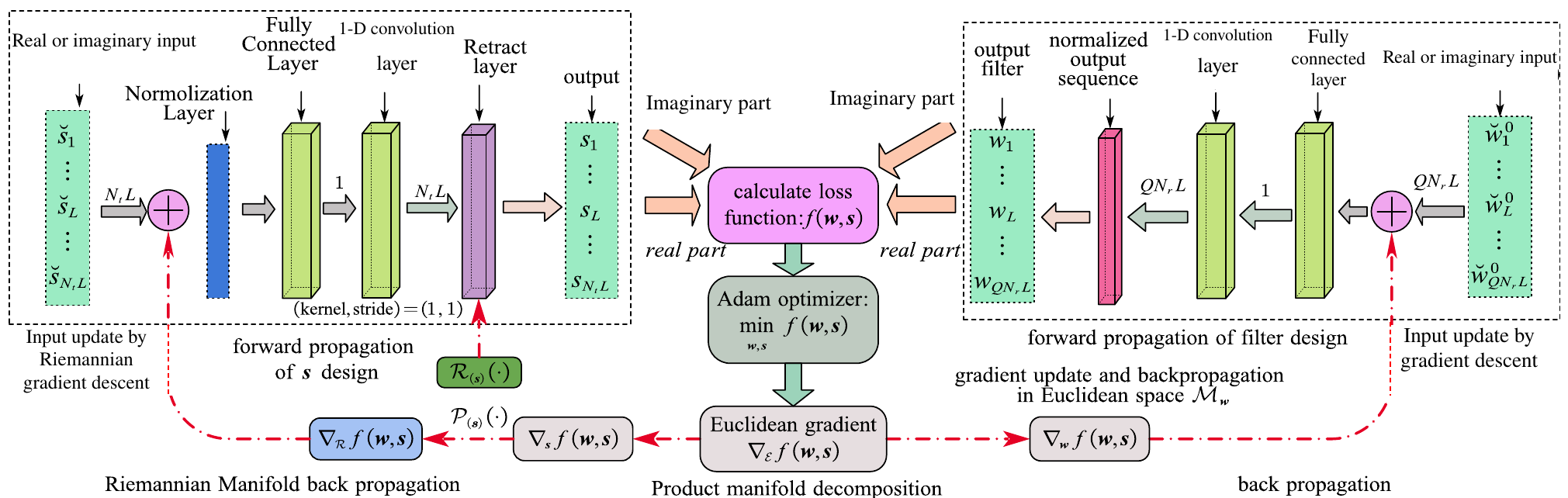}
\caption{Model-driven network obtained by unrolling Riemannian gradient descent~\cite{jiaRiemannian2025}.}
\label{JiaFigure}
\end{figure*}

\begin{figure*}[!t]
\centering
\subfloat[Space--time filtering results for the methods compared.]{\includegraphics[width=.465\textwidth]{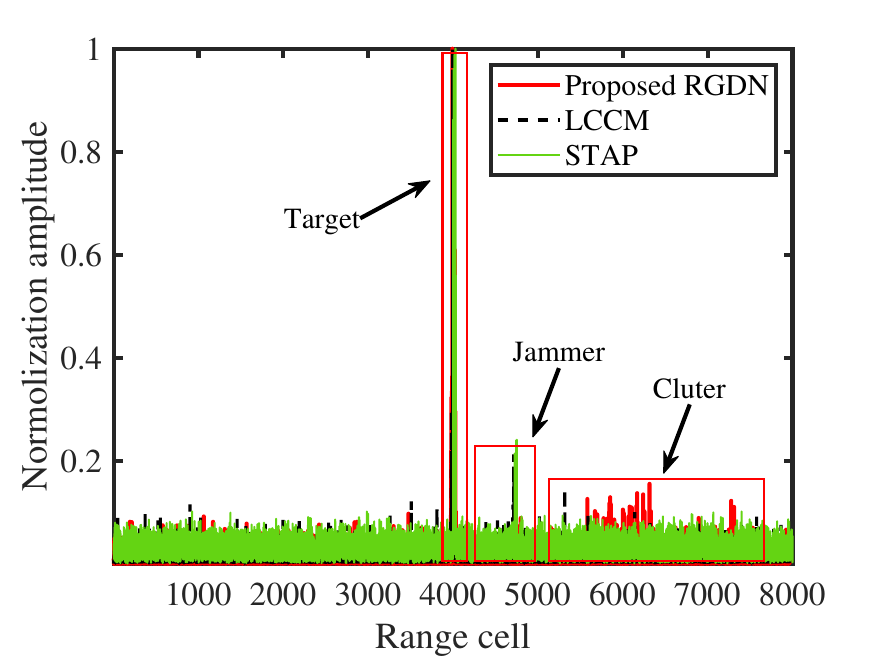}}\hfil
\subfloat[Probability of detecting a weak target.]{\includegraphics[width=.465\textwidth]{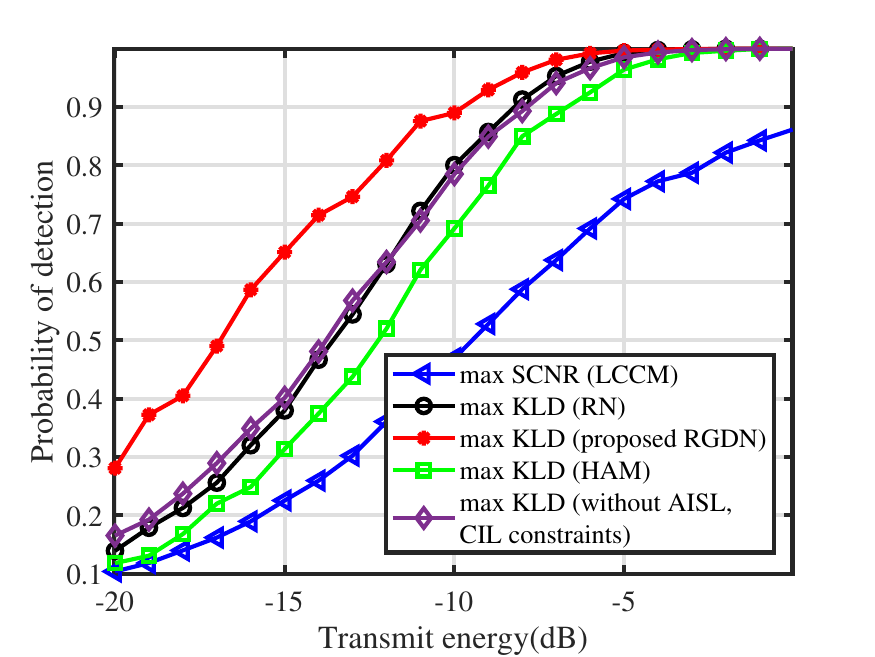}}
\caption{Mainlobe jamming suppression and weak-target detection with manifold unrolling~\cite{jiaRiemannian2025}.}
\label{fig:Riemannian2025}
\end{figure*}

For nonlinear constant-modulus constraints, the network can reproduce the iterative algorithm on a manifold. One approach formulated waveform design as unconstrained minimization on the complex circle manifold and unrolled Riemannian gradient descent into cascaded layers~\cite{zhaoMIMO2024}. Riemannian gradient networks use tangent-space gradient updates and retraction mappings to maximize KL divergence~\cite{jiaRiemannian2025} and minimize interference energy~\cite{qiuLearningenhanced2025}. The retraction in Fig.~\ref{JiaFigure} restores the waveform modulus after each update. Fig.~\ref{fig:Riemannian2025} shows the resulting interference suppression performance.

Unrolled models can incorporate learned corrections for departures from the assumed signal model. In simulations of airborne radar, a sparse recovery network estimated the clutter spectrum and a cycle-consistent adversarial network reduced distortions caused by nonideal array and clutter conditions~\cite{zouDUCGSTAPMethod2022}. In single-channel SAR simulations with platform motion errors, an unrolled robust principal component analysis encoder separated stationary scenes from moving targets. A decoder reconstructed the radar echoes for self-supervised training~\cite{puRPCAAENetClutter2024}. For overparameterized LISTA and ADMM-CSNet models with smooth thresholding, Shah \emph{et~al.}~\cite{shahOptimizationGuarantees2024} derived conditions on network width and training set size for convergence of the training loss toward zero.

Hybrid models also support state estimation. A recurrent network used estimates from an interacting multiple model filter to discriminate lateral maneuvers~\cite{xuLateralManeuver2024}. In maneuvering target tracking, a classifier assigned probabilities to the motion models and combined the estimates of parallel recurrent trackers~\cite{yangInteractiveMultiple2024,YangYiChengYiZhongJiYuShenDuXueXiDeDuoZhuangTaiRongHeJiDongMuBiaoGenZongSuanFaFuShiPin2025}. For arrays with gain and phase errors, a network unrolled alternating minimization to jointly calibrate the array and estimate directions of arrival~\cite{zhuArrayErrorSelfCalibration2025}. A related objective in mainlobe interference suppression is to maintain phase continuity across pulses. A model-based solution used robust independent component analysis with complex Newton updates to stabilize the separating vector~\cite{heMainlobeInterference2025}.

Inference can also be made interpretable by incorporating physics into the computational domain and the operations of network components. Examples include complex arithmetic and network modules that implement analytical operators.

\begin{figure}[!t]
\centering
\includegraphics[width=.94\columnwidth]{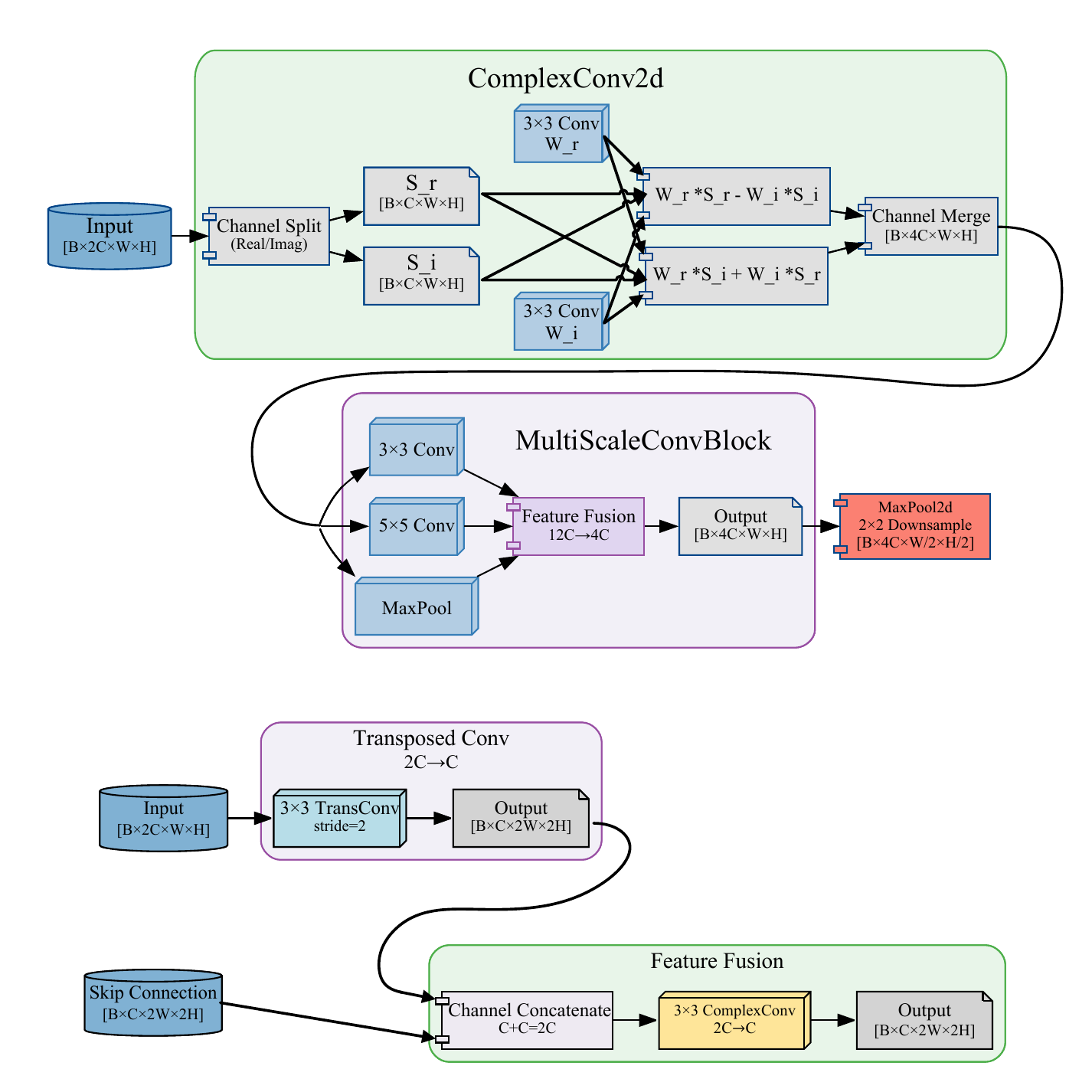}
\caption{U-shaped complex-valued network for mainlobe deceptive jamming suppression in FDA--MIMO radar~\cite{wangUCCNNUshapedComplex2025}.}
\label{UCVNN}
\end{figure}

Complex-valued neural networks (CVNNs) process the real and imaginary parts of the signal jointly. Wirtinger calculus provides a framework for differentiating complex-valued operations with a real loss. Examples include wavelet convolution and attention for sea clutter suppression~\cite{xuEndtoendSeaClutter2025} and the U-shaped complex network in Fig.~\ref{UCVNN} for mainlobe deceptive jamming suppression in FDA--MIMO radar~\cite{wangUCCNNUshapedComplex2025}. In automotive radar measurements, multiantenna complex-valued CNNs improved phase reconstruction and angle estimation after interference mitigation~\cite{fuchsMultiantennaRadarSignal2025}.

For broadband MIMO beamforming, a complex-valued CNN predicted array weights without explicitly inverting a covariance matrix~\cite{wuComplexConvolutionalNeural2024}. In radar adaptive detection, a complex-valued CNN estimated clutter covariance for an adaptive normalized matched filter. Tests on simulated and measured sea clutter showed higher detection probabilities than the real-valued counterpart~\cite{kangClutter2023}. Other applications include multidomain signal classification~\cite{dengComplexvalued2025}, multilabel recognition of compound jamming~\cite{mengMultilabelRadar2023}, maritime target detection with limited training data~\cite{wangOvercomingDataScarcity2025}, and polarimetric SAR classification~\cite{zhangComplexvalued2017}. Pruning reduced the inference time of a complex-valued CNN for radar jamming recognition~\cite{zhangFastComplexValued2021}.

Network modules can implement signal processing operators directly. In SAR amplitude images, a feature decomposition module based on nonnegative matrix factorization separated radio interference from background features~\cite{shenLightweightNetworkRadio2025}. Complex sinc filters learned the center frequencies and bandwidths of passbands directly from raw radar data~\cite{biswasCVSincNetLearningComplex2023}. Related filter banks used Gaussian, gammatone, and Ricker functions for radio-frequency classification~\cite{biswasPLFNetsInterpretableComplexvalued2024}. In CV-SAGAN, a generator learned the clutter distribution and suppressed clutter, and complex-valued self-attention refined the detection of sparse targets~\cite{wuCVSAGANComplexvaluedSelfattention2023}. In SAR imaging, a dual-path residual network used frequency-domain attention to link local and global features for comb-spectrum jamming suppression~\cite{wangInterferenceSuppression2023}.

The structure of the observations also guides network design. A multimodule STAP network used the clutter ridge to partition the angle--Doppler domain nonuniformly~\cite{liaoSpacetimeAdaptiveProcessing2025}. For sea clutter, a self-attention network predicted returns across adjacent range cells, followed by cross-spectral analysis and bandpass filtering~\cite{liSea2025}. A tensor network used inverse Tucker decomposition to compress the mapping from a rectangular array's covariance tensor to two-dimensional direction estimates~\cite{zhengDeepTensor2024}. In phase-coded MIMO radar, a wavelet-based U-Net separated nonorthogonal waveforms and recovered phase under Doppler shifts in simulations~\cite{qiuNonlinear2026}.

\subsection{Characteristics and Limitations of MDAU-Net}

Mapping iterative physical computations or analytical operators onto the network architecture gives MDAU-Net three advantages.

\begin{enumerate}
\item \emph{Interpretable inference.} Intermediate outputs and parameters, such as filter weights and step sizes, have explicit physical counterparts that make the inference process interpretable.
\item \emph{Reduced training data requirements.} Preserving the structure of the algorithm narrows the hypothesis space, facilitates convergence with limited training data, and reduces dependence on large datasets.
\item \emph{Computational efficiency.} Deep unrolling replaces repeated iterations with a forward pass of fixed depth. This can reduce processing time to milliseconds and meet real-time radar processing requirements.
\end{enumerate}

Three limitations affect practical deployment.

\begin{enumerate}
\item \emph{Sensitivity to physical model mismatch.} Performance depends on how well the underlying analytical model captures properties such as clutter sparsity and low-rank interference. Inference can deteriorate when the electromagnetic environment deviates from these assumptions.
\item \emph{Difficulty of optimizing cascaded operators.} Nonlinear complex-valued operations, such as high-dimensional singular value decomposition and algebraic factorization, can disrupt gradient propagation and increase the risk of vanishing or exploding gradients during training.
\item \emph{Limited software and hardware support.} Most deep learning frameworks and hardware accelerators are optimized for real-valued arithmetic. Limited support for complex tensors and complex gradient propagation can reduce compilation efficiency and impede deployment of large complex-valued and unrolled networks.
\end{enumerate}

\section{C-III\quad Domain Knowledge-Embedded Networks}

Domain knowledge-embedded networks emphasize the interpretability of modules and their outputs at the system level. Deep neural networks, including deep reinforcement learning and parameter estimation networks, often generate policies within a conventional processing algorithm or a tactical state machine. Their outputs are control commands with direct physical meaning, such as beam dwell time, operating frequency, and transmit power allocation. The definition of the state space, constraints on the action space, and rewards based on physical performance metrics jointly establish the physical meaning and bounds of system behavior. Data-driven exploration generates local policies, while radar physics and conventional operating logic govern overall behavior. Table~\ref{Tab:PSMCF_Summary} summarizes the characteristics of these methods and the associated literature, including reviews of cognitive decision-making.

\begin{table*}[!t]
\centering
\caption{Summary of Domain Knowledge-Embedded Networks}
\label{Tab:PSMCF_Summary}
\footnotesize
\setlength{\tabcolsep}{3.2pt}
\renewcommand{\arraystretch}{1.22}
\begin{tabularx}{\textwidth}{@{}>{\raggedright\arraybackslash}p{.145\textwidth}>{\raggedright\arraybackslash}p{.17\textwidth}YY>{\raggedright\arraybackslash}p{.13\textwidth}@{}}
\toprule
\textbf{Framework} & \textbf{Radar task} & \textbf{Advantages} & \textbf{Limitations} & \textbf{References}\\
\midrule
Environmental parameter estimation and adaptive processing & Clutter covariance estimation, space--time filtering, and detection & The estimated matrix can be compared directly with spectral structure, filter weights, and detection statistics. & Heterogeneous reference samples and biased estimates of small eigenvalues affect matrix inversion. & Network estimates~\cite{kangClutter2023,liaoSpacetimeAdaptiveProcessing2025}\newline Conventional baseline~\cite{enenLin1999RobustSTAP}\\
\midrule
Reinforcement learning with physical performance constraints & Mode selection, power allocation, and UAV trajectory control & Rewards can balance detection, spectrum use, and resource costs. & Large state and action spaces slow exploration. & \cite{zhaoAntijammingDecisionmaking2025,zhengAirborneRadar2022,xiaoDeepReinforcement2024,liuJointTrajectorySpectrum2026,ailiyaAdaptation2022,gaoReinforcementLearningbased2025,zhangIntelligentSuppression2023,zhangIntelligentSuppression2024,zhouFDAPowerCountermeasures2024,zhangReinforcementLearningBased2025}\\
\cmidrule{2-5}
& Waveform, beam, and antenna pattern design & Feedback guides waveform selection and adjustment of transmit weights. & Performance depends on the observations available to the agent. & \cite{zhangCognitiveConformal2022,azizAntijammingRadar2024,ahmedMIMORL2021,WuXiJieYiZhongJiYuQiangHuaXueXiDeFenBuShiMIMOLeiDaDuoMuBiaoJianCeFangFa2026,yuanReinforcementlearningenhancedAdaption2024,zhaiDualfunctionalIRS2025,zhaiReinforcementLearning2023}\\
\midrule
Multiagent coordination and games & Cooperative detection, tracking, and resource scheduling & Networked sensors coordinate power, beam assignment, and dwell time. & Communication delays affect coordination. Equilibrium guarantees depend on the game model. & \cite{gaoReinforcementLearningbased2025,pengEnhancedRadar2024,wuReinforcementLearningBased2019,LiHaoQingJiYuMoXingZhiShiRongHeDeTuShenJingWangLuoDuoLeiDaXieTongRenWuDiaoDuSuanFaFuShiPin2025,heCountermeasureGame2021,qiCooperative2024,sunAntiDeception2024a,sunDynamic2025,sunResource2022,sunRobust2024,zhangJoint2020,zhangNetworkedBeam2025,xiongMultitargetPursuit2025,xuBeam2024,yiResource2020,yuan2024decentralized,dingCooperativeNode2022,zhangTrackingMode2026}\\
\midrule
Adversary models & Inference of jammer objectives and modeling of threats & Distinguishes radar decisions from the jammer's observed actions. & A jammer's objectives may be only partially observable. & Inference~\cite{jainAdaptiveECCM2023}\newline Threats~\cite{yangVariationalAutoencoder2025,sunMultisourceCollaborative2024,ZhangDaLinMianXiangZuWangLeiDaGanRaoRenWuDeDuoGanRaoJiZiYuanLianHeYouHuaFenPeiFangFaFuShiPin2021}\\
\midrule
Cognitive control and metacognition & Strategy selection and protection of sensing objectives & Feedback supports waveform selection and adaptation to spectrum occupancy. & Concealing sensing objectives can reduce estimation accuracy. & \cite{pattanayakMetacognitive2023,Martone2020,Martone2021}\newline Optimization baseline~\cite{wenCognitiveAntideceptionjamming2019}\\
\midrule
Digital twins and experimental validation & Offline training and prototype testing & Hardware tests expose sensitivity to interference and sensing latency. & Transfer depends on how closely training conditions match hardware and field conditions. & \cite{wanRadarSim2026,thorntonExperimental2020,enmeRavenscroft2018Notching,enmeSlavik2019Cognitive}\\
\midrule
Foundations and reviews & Cognitive radar, resource management, and perception & Link radar decision models to sensing and signal processing. & --- & Control~\cite{CuiGuoLongRenZhiLeiDaBoXingYouHuaSheJiFangFaZongShu2019,grecoCognitiveRadars2018,gurbuzOverview2019,haykinCognitiveDynamic2012,haykinCognitiveRadar2012,HuangJiYuLeiDaZiYuanGuanLiJiShuFaZhanYanJiuZongShu,XuFengJuShenLeiDaDeGaiNianJiaGouHeFaZhan2026,YiWeiDuoLeiDaXieTongTanCeJiShuYanJiuJinZhanRenZhiGenZongYuZiYuanDiaoDuSuanFa2023,YuRuoFengMianXiangBuTongLeiDaRenWuDeRenZhiBoXingYouHuaZongShu2022,ZhangLeiLeiDaZuWangXiTongDuiKangYouYuanGanRaoFangFaZongShu2023,hashmiRRM2023}\newline Perception~\cite{HeYouLeiDa2025,ChenXiaoLongLeiDaWeiRuoMuBiaoZhiNengHuaChuLiJiShuYuYingYong2024,gengDeeplearningRadar2021,wrabelSurveyArtificial2021}\\
\bottomrule
\end{tabularx}
\end{table*}

\subsection{Reinforcement Learning and Cognitive Decision-Making}

\begin{figure*}[!t]
\centering
\includegraphics[width=.85\textwidth]{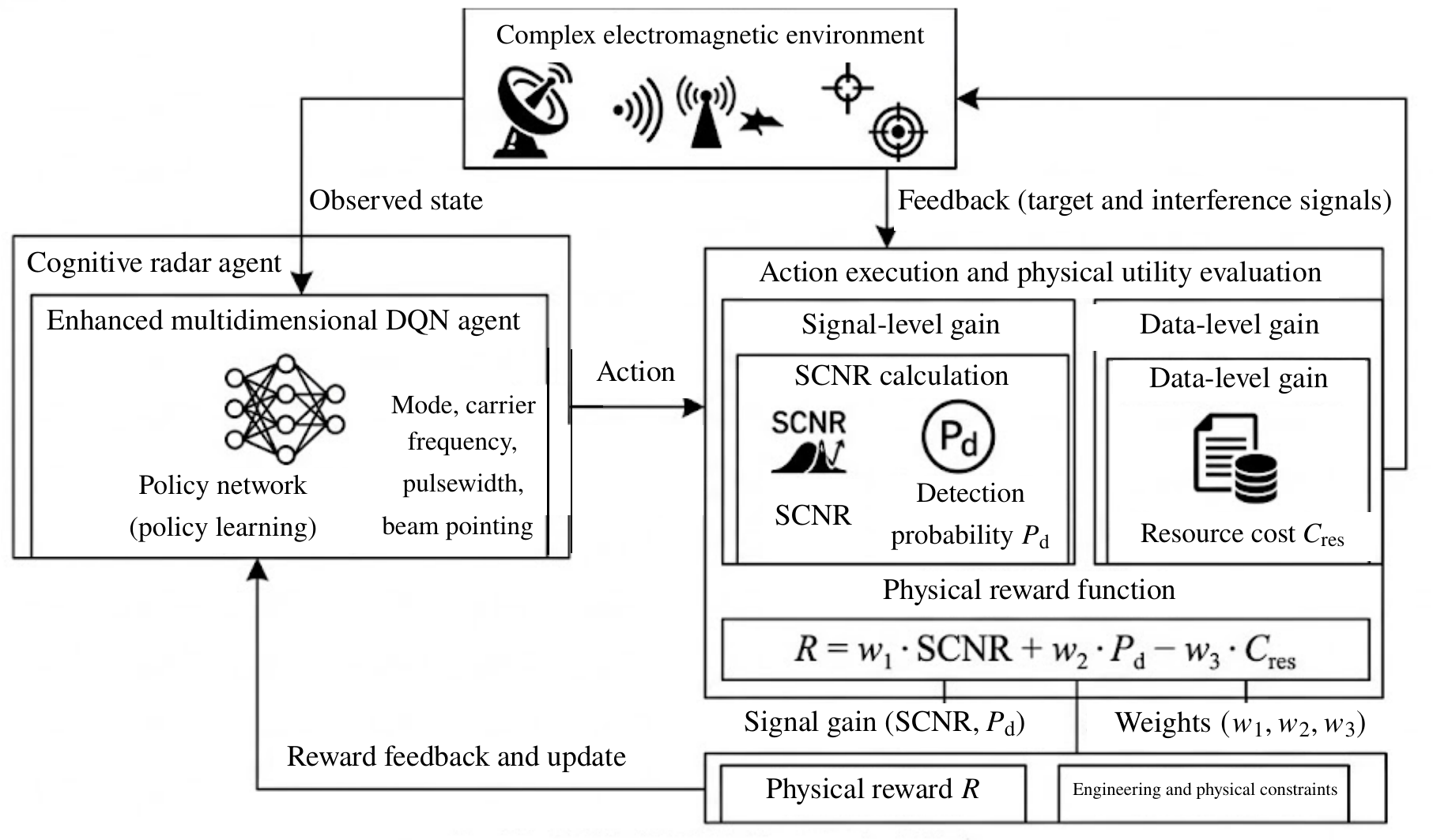}
\caption{Illustrative radar decision loop with the composite reward in~\eqref{eq:reward}.}
\label{fig:rl}
\end{figure*}

\textbf{Reinforcement learning with physical performance constraints.}
Fig.~\ref{fig:rl} illustrates how physical performance measures enter a radar decision loop. In a phased-array radar, Zhao \emph{et~al.}~\cite{zhaoAntijammingDecisionmaking2025} combined per-pulse detection outcomes with gains from active and passive countermeasures. A networked radar study used detection probability as the reward for switching between detection and covert operation~\cite{zhangReinforcementLearningBased2025}. A reward based on SINR alone may favor higher transmit power or longer coherent processing intervals. To illustrate the tradeoff between detection and resource use, we consider the composite reward
\begin{equation}\label{eq:reward}
 R = w_1 \cdot \text{SCNR} + w_2 \cdot P_d - w_3 \cdot C_{\text{res}},
\end{equation}
where SCNR denotes the signal-to-clutter-plus-noise ratio, $P_d$ is the probability of detection, $C_{\text{res}}$ quantifies computational or spectrum use, and $w_1$, $w_2$, and $w_3$ weight the terms. The first two terms favor clutter suppression and detection. The last penalizes resource use. Hard resource limits can be enforced by restricting the available actions.

For airborne radar, a dueling double deep Q-network selected a waveform strategy in a Markov decision process under clutter and jamming. An iterative transformation then generated the time-domain waveform~\cite{zhengAirborneRadar2022}. For interference suppression, a variable greedy policy and double-depth prioritized experience replay helped an agent learn which available method to select in simulations~\cite{xiaoDeepReinforcement2024}.

For repeater jamming, reinforcement learning guided the design of waveform sets with low cross-correlation to suppress out-of-sequence returns~\cite{azizAntijammingRadar2024}. In a conformal phased array, a deep reinforcement learning controller adjusted antenna phases for beam steering, which was evaluated using measured radiation patterns~\cite{zhangCognitiveConformal2022}. A model-based alternative used angle clustering to locate deceptive jammers and nested ADMM to place notches in a phase-only transmit pattern~\cite{wenCognitiveAntideceptionjamming2019}.

In networked unmanned aerial vehicle (UAV) radars, Wu \emph{et~al.}~\cite{wuReinforcementLearningBased2019} used Q-learning to coordinate relay motion, radar frequency, and antenna pointing under jamming. To maintain communication links within a UAV swarm under jamming, Liu \emph{et~al.}~\cite{liuJointTrajectorySpectrum2026} combined a deep recurrent Q-network with SINR feedback to adapt flight trajectories and spectrum use jointly.

Zhang \emph{et~al.}~\cite{zhangIntelligentSuppression2023,zhangIntelligentSuppression2024} used retroactive Q-learning and its deep variant to select the order of radar interference suppression operations based on the observed interference state. In FDA radar simulations, Zhou \emph{et~al.}~\cite{zhouFDAPowerCountermeasures2024} used multiagent reinforcement learning to allocate transmit power across frequency bands according to the jamming power sensed in each band.

In massive MIMO radar, reinforcement learning guided transmit beamforming to focus energy on selected range--angle cells~\cite{ahmedMIMORL2021}. A distributed MIMO radar used detection feedback to optimize its waveforms for multitarget detection~\cite{WuXiJieYiZhongJiYuQiangHuaXueXiDeFenBuShiMIMOLeiDaDuoMuBiaoJianCeFangFa2026}. In dual-function systems, one approach optimized the reflection coefficients of an intelligent reflecting surface~\cite{zhaiDualfunctionalIRS2025}, while another embedded communication data in the radar waveform through complex beampattern modulation~\cite{zhaiReinforcementLearning2023}.

\textbf{Multiagent coordination and games.}
Radar networks coordinate sensing resources through games and constrained optimization. A cooperative game allocated power for low-altitude target detection~\cite{qiCooperative2024}. For multistatic radars facing multiple jammers, He and Su~\cite{heCountermeasureGame2021} established the existence and uniqueness of a Nash equilibrium in their model and studied joint beamforming and power allocation. A graph neural network used model knowledge to schedule tasks across radars~\cite{LiHaoQingJiYuMoXingZhiShiRongHeDeTuShenJingWangLuoDuoLeiDaXieTongRenWuDiaoDuSuanFaFuShiPin2025}.

Under deception jamming, joint radar assignment and power allocation supported false-target discrimination and tracking~\cite{sunAntiDeception2024a}. Under suppression jamming, studies optimized transmit and receive beampatterns in colocated MIMO radar~\cite{sunDynamic2025} and allocated beams and dwell times in a phased-array network~\cite{xuBeam2024}. Networked radars also coordinated beams to suppress interference from multiple jammers~\cite{zhangNetworkedBeam2025}. Other studies addressed missed detections~\cite{sunResource2022}, uncertainty in target parameter estimates~\cite{sunRobust2024}, subarray selection in clutter~\cite{zhangJoint2020}, and discrete tracking modes~\cite{zhangTrackingMode2026}.

On the jammer side, a variational autoencoder used mutual information to encode multifunction radar states more compactly and accelerate learning in a jamming decision network~\cite{yangVariationalAutoencoder2025}. Threat models include coordinated false targets~\cite{sunMultisourceCollaborative2024} and joint beam and power allocation across jammers~\cite{ZhangDaLinMianXiangZuWangLeiDaGanRaoRenWuDeDuoGanRaoJiZiYuanLianHeYouHuaFenPeiFangFaFuShiPin2021}.

A radar and a self-defense jammer coordinated frequency use through reinforcement learning subject to mutual interference constraints~\cite{gaoReinforcementLearningbased2025}. In a radar--jammer game, Peng \emph{et~al.}~\cite{pengEnhancedRadar2024} combined neural fictitious self-play with multiagent learning and reported behavior close to a Nash equilibrium in simulations. Jain \emph{et~al.}~\cite{jainAdaptiveECCM2023} used inverse reinforcement learning to estimate the jammer's utility from its responses and adapted the radar strategy in a principal--agent model. In networked UAV radars, Wu \emph{et~al.}~\cite{wuReinforcementLearningBased2019} used the information gained about the target as the reward. For angle estimation, this reward balanced the signal-to-interference ratio against angular resolution.

\textbf{Digital twins and simulation-to-real transfer.}
Metacognition governs the choice of sensing policy. A radar can select a coexistence strategy from observed spectrum occupancy~\cite{Martone2020} or choose a waveform according to the current sensing task~\cite{Martone2021}. Pattanayak \emph{et~al.}~\cite{pattanayakMetacognitive2023} examined how a radar can trade target estimation accuracy for concealment of its utility function from an observer using inverse reinforcement learning.

\begin{figure}[!t]
\centering
\includegraphics[width=.5\textwidth]{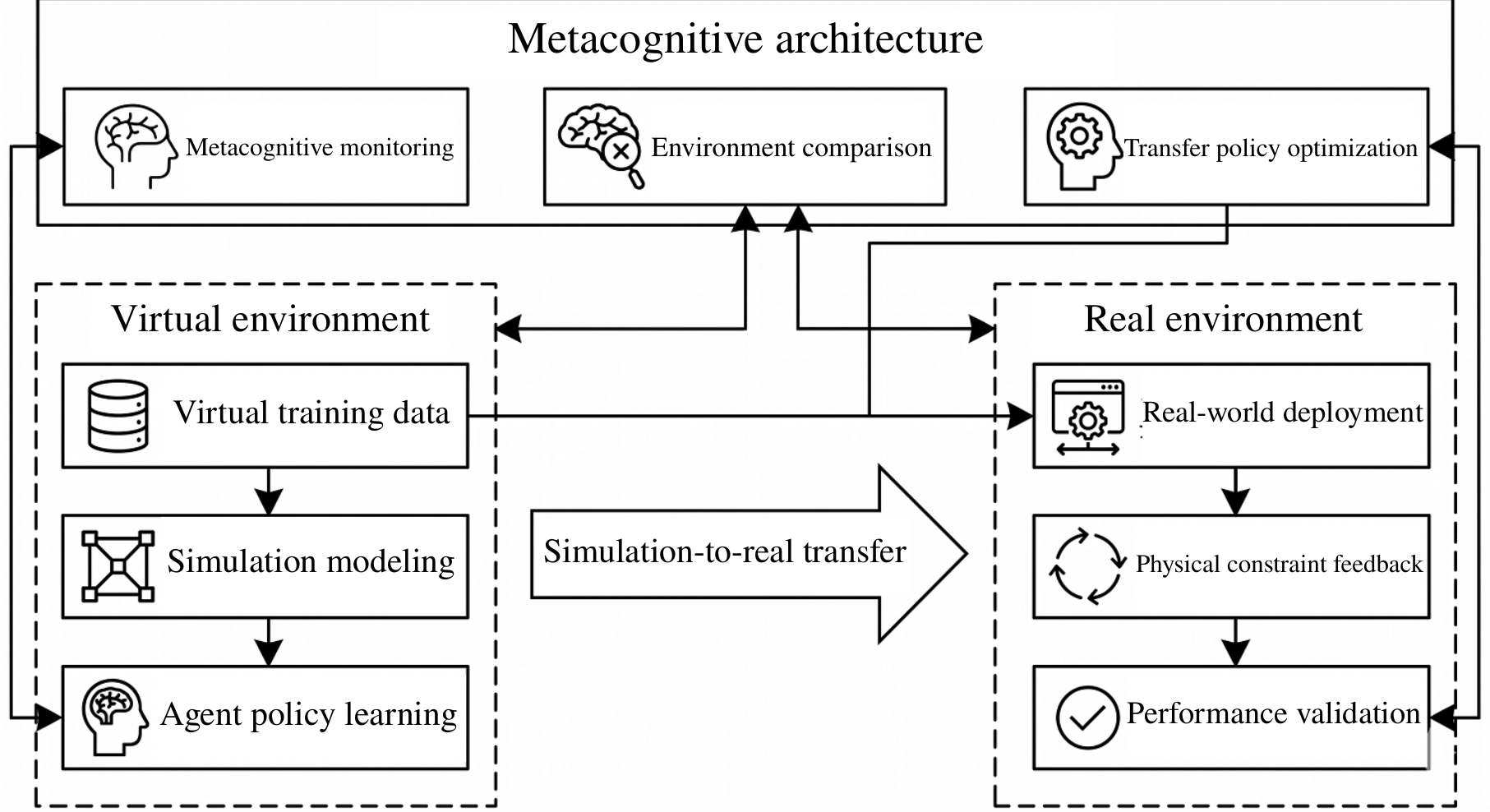}
\caption{Conceptual workflow for comparing simulated and physical environments and evaluating radar policy transfer.}
\label{fig:meta}
\end{figure}

Fig.~\ref{fig:meta} outlines a possible workflow for evaluating policy transfer. A two-level controller could first select a discrete response and then adjust continuous waveform parameters. Testing such a controller requires comparing the simulated response with hardware measurements. RadarSim combined scenario modeling, hardware-in-the-loop simulation, and closed-loop testing in a distributed radar case study~\cite{wanRadarSim2026}. In a separate prototype experiment, Thornton \emph{et~al.}~\cite{thorntonExperimental2020} trained policies offline on measured subband interference and noise, then evaluated waveform selection on a software-defined radar.

The delay between sensing and waveform adjustment matters when spectrum occupancy changes within a coherent processing interval. Ravenscroft \emph{et~al.}~\cite{enmeRavenscroft2018Notching} combined free-space radar measurements with separately recorded frequency-hopping interference and assessed how this delay affected spectral notching. In automotive radar, Slavik and Mishra~\cite{enmeSlavik2019Cognitive} adapted chirp bandwidth and transmission timing and evaluated signal separability using a corner reflector in a parking garage.

\subsection{Characteristics and Limitations of DKE-Net}

Physically meaningful modules and cognitive decision-making extend explainable radar AI to system-level decisions. DKE-Net offers two main advantages.

\begin{enumerate}
\item \emph{Reduced reliance on static rule bases.} Interaction with the electromagnetic environment allows a system to explore new combinations of strategies beyond those specified in conventional hand-crafted anti-jamming rule bases. This improves its ability to respond to unfamiliar interference.
\item \emph{Joint scheduling of physical resources.} The system can jointly allocate spatial resources through beam dwell, temporal resources through pulse repetition frequency partitioning, frequency resources through carrier agility, and energy. Constraints on network coordination reduce mutual interference and can improve overall operational effectiveness.
\end{enumerate}

Three issues constrain deployment.

\begin{enumerate}
\item \emph{Sample acquisition costs and convergence.} Training policies in high-dimensional continuous action spaces generally requires many interactions. Long training cycles make it difficult to meet the rapid response requirements of operational environments.
\item \emph{Interaction costs and risks of trial and error.} Random exploration entails risk during actual radar engagements. Inappropriate actions, such as an unsuitable allocation of transmission parameters, can expose the radar to interception or jamming.
\item \emph{Domain shift in simulation-to-real transfer.} Offline pretraining in digital simulators reduces the cost of physical trials. Current mathematical models have difficulty reproducing nonlinear scattering and channel fading in real environments. Mismatch between simulated and actual conditions can degrade the performance or adaptability of pretrained policies after deployment.
\end{enumerate}

\section{Open Problems and Future Directions}

Several implementation challenges remain for physically interpretable AI in digital array radar. The literature points to five research directions.

\begin{enumerate}
\item \emph{Simulation-to-real transfer learning.} Most current studies train models on idealized simulations with Gaussian backgrounds. Nonstationary clutter, nonlinear hardware distortion, and unknown combinations of interference in actual electromagnetic environments introduce domain shifts that degrade performance on measured data. Digital twins could support high-fidelity electromagnetic simulation. Domain adaptation and meta-transfer learning could allow models to learn physical mechanisms from simulations and adapt to real radar operating conditions using few measured samples.

\item \emph{Reducing dependence on labels.} Large collections of paired interference-contaminated and clean radar signals are difficult to obtain. The prevalence of supervised learning limits applicability in noncooperative environments. Physically consistent self-supervised learning could use cross-channel phase consistency, temporal continuity, and multiview geometric consistency to design pretext tasks. Large-scale pretraining on unlabeled data through masked reconstruction and related methods could capture intrinsic signal representations, followed by fine-tuning on a small number of samples for downstream tasks.

\item \emph{Lightweight algorithms and edge deployment.} A fixed number of iterations reduces the computational cost of unrolled networks, but each layer still requires numerous matrix multiplications and high-dimensional convolutions. Existing deep networks struggle to meet microsecond-scale latency requirements on airborne and missile-borne radar platforms with limited computing power and tight energy budgets, including field-programmable gate arrays and digital signal processors. Research opportunities include pruning, mixed-precision quantization, and physical knowledge distillation for physics-based networks, along with dedicated hardware accelerators for complex-valued and unrolled networks.

\item \emph{Adversarial robustness and AI security.} As radars increasingly rely on AI, jammers may target radar models with adversarial examples. Small perturbations can cause deep networks to make incorrect classification or filtering decisions. Future work could establish evaluation procedures for adversarial attacks and defenses in radar AI. Physical constraints could restrict the feasible set of adversarial perturbations. Incorporating generated adversarial examples into training could also improve robustness against deliberate electromagnetic attacks.

\item \emph{Radar foundation models.} General-purpose foundation models have emerged in computer vision and natural language processing. Most radar models remain task specific and have limited generalization capability. New architectures could learn general electromagnetic signal representations through large-scale self-supervised pretraining on multiband data from synthetic aperture radar (SAR), inverse SAR (ISAR), and MIMO radar. Prompting or fine-tuning could enable a single model to support detection, tracking, imaging, and anti-jamming.
\end{enumerate}

\section{Conclusion}

In complex electromagnetic environments and electronic warfare, model mismatch and parameter tuning limit conventional analytical approaches to radar signal processing. Purely data-driven deep learning methods offer limited insight into their decisions and may generalize poorly. This review examined how physical models and data-driven learning can be combined for anti-jamming and clutter suppression in digital array radar. We proposed a three-part taxonomy of explainable AI.

Physics-guided representation and constraint networks embed transform-domain features at the input and regularize the loss at the output. These operations constrain the solution space and improve physical consistency when training samples are scarce. Model-driven learning and algorithm unrolling networks map the structure of physics-based algorithms onto network topologies through deep unrolling and complex-domain operations, making inference interpretable. Domain knowledge-embedded networks incorporate physical performance metrics into reinforcement learning or modular architectures to explain decisions in radar resource scheduling and adversarial games.

Embedding the laws of electromagnetics in neural networks can reduce dependence on large labeled datasets, improve generalization in nonstationary environments, and provide a theoretical basis for decisions in intelligent radar systems. Closer integration of analytical physical models and AI could further improve the environmental adaptability, resource scheduling efficiency, and adversarial robustness of digital array radars.

\bibliographystyle{IEEEtran}
\bibliography{references}

\begin{IEEEbiography}[{\includegraphics[width=1in,height=1.25in,clip,keepaspectratio]{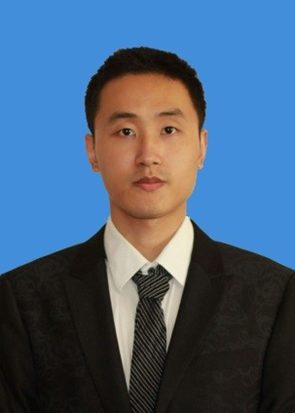}}]{Yizhen Jia}{\space} (Member, IEEE) received the B.S. degree in communication engineering from the School of Electronic and Information Engineering, Sichuan University, Sichuan, China, in 2012, the M.E. and Ph.D. degree in communication and information system in the University of Electronic Science and Technology of China (UESTC), Chengdu, China, in 2026. From 2012 to 2020, he was an engineer of the radar research institute, Chongqing, China. Since 2026, he has been with the School of of Air Traffic Management, Civil Aviation Flight University of China (CAFUC), where he is currently an Associated Professor and the Deputy Director of Satellite Internet System Application Technology Center of . His research interests include antenna, intelligent signal processing, array signal processing, convex optimization, deep learning and radar waveform design. 
\end{IEEEbiography}
\end{document}